# Pretrained Machine Learning Potential Descriptors Improve NMR Shielding Predictions for Large Molecules

Ryoichi Uchiyama[a], Yuya Nakajima[b,c], Yuta Tanaka[c], Junji Seino[a,b,*]

[a] Department of Chemistry and Biochemistry, Graduate School of Advanced Science and Engineering, Waseda University, Tokyo, 169-8555, Japan

[b] Waseda Research Institute for Science and Engineering, Waseda University, Tokyo, 169-8555, Japan

[c] AI Innovation Department, ENEOS Holdings, Inc., 8, Chidoricho, Nakaku, Yokohama, Kanagawa, 231-0815, Japan

E-mail: j-seino@aoni.waseda.jp

**Abstract**

To predict isotropic $^{13}C$ and $^{1}H$ nuclear magnetic resonance (NMR) shielding constants in larger molecules, we trained an E(n)-equivariant graph neural network (EGNN) on small molecules from QM9NMR, using atomic descriptors from pretrained machine learning interatomic potentials as node features and pairwise descriptor similarities and distances as edge features. With descriptors from the equivariant Smooth Energy Network (eSEN), the model gave a lower mean absolute error (MAE) than the EGNN without descriptors for both nuclei on the QM9NMR test set and all four external data sets, reducing the $^{13}C$ MAE from 16.33 to 1.69 ppm for 12 drug molecules. Against density functional theory reference values calculated here for 17 molecules with 25–136 heavy atoms, EGNN-eSEN gave smaller errors for both nuclei in every molecule (per-molecule $^{13}C$ MAEs averaged over two training runs, 1.7–20.4 ppm versus 34.5–327 ppm for the EGNN without descriptors). EGNN-eSEN gave $^{13}C$ MAEs below 6 ppm for 14 molecules, including gramicidin A (136 heavy atoms), and lower $^{13}C$ MAEs than a baseline with local edges and local geometric features for all 17 molecules, whereas the local baseline gave lower $^{1}H$ MAEs for 11.

## 1. Introduction

Nuclear magnetic resonance (NMR) chemical shifts reflect the chemical environment of each atom and help determine molecular structures. Density functional theory (DFT) can be used to calculate nuclear magnetic shielding constants and predict the corresponding chemical shifts.[1–3] Comparing the predicted shifts with experimental values helps evaluate the proposed structures and stereochemistry of natural products and synthetic intermediates.[4–6] Geometry optimization and shielding calculations require more time as the molecule becomes larger.[7] The cost increases further when several isomers or conformers must be considered. Faster methods for predicting NMR properties are therefore needed when studying large molecules or comparing many candidate structures.

Machine learning methods have been developed to reduce the cost of predicting DFT shielding constants and experimental chemical shifts.[8] Several methods combine descriptors of atomic environments with kernel regression.[9–11] The QM9NMR data set[12] contains shielding constants for approximately 130,000 QM9 molecules and has been used to train kernel regression models.[12,13] Experimental chemical shifts from nmrshiftdb2[14] have been used to train graph neural networks (GNNs),[15,16] and other GNNs have been trained on chemical shifts calculated from DFT shielding constants.[17] For example, ChemicAl Shift CAlculation with DEep learning (CASCADE)[17] was trained on three-dimensional molecular structures and DFT-derived $^1H$ and $^{13}C$ chemical shifts, with additional transfer learning on experimental $^{13}C$ shifts. Comparing the CASCADE predictions with experimental values has also helped distinguish candidate structures, including stereoisomers. NMRNet[18] is a transformer model pretrained on molecular structures and then fine-tuned on NMR data. It predicts both shielding constants in QM9NMR and experimental chemical shifts in nmrshiftdb2 with high accuracy.

A test set drawn from the same distribution as the training data measures prediction accuracy within the size range represented by those data. A test on larger molecules examines how well the model extrapolates beyond that range. QM9 molecules contain at most nine heavy atoms. Kernel regression models trained on QM9NMR showed larger errors in $^{13}C$ shielding constants when tested on external data sets that included drug molecules with up to 23 heavy atoms.[12,13,19] GNNs trained on small graphs can also lose accuracy when applied to larger graphs.[20] DFT reference values for molecules larger than those studied previously would allow us to test how accurately a model trained on small molecules predicts shielding constants for individual atoms.

Atomic representations learned from other properties may extend the range of NMR models trained on small molecules. For example, machine learning interatomic potentials (MLIPs) pretrained on large sets of first-principles calculations provide atomic descriptors that have been used to predict other properties.[21,22] In our previous study, we used atomic representations from the PreFerred Potential (PFP)[23] as node features in an E(n)-equivariant graph neural network (EGNN).[24] The resulting EGNN-PFP model improved the accuracy of molecular property predictions for QM9 molecules and transition metal complexes.[22] For NMR prediction, atomic representations from MACE-OFF23 and the Materials 3-body Graph Network (M3GNet) have been used in kernel regression models trained on QM9NMR and tested on drug molecules.[19] Another study used MACE-OFF23 atomic representations in a GNN with edges between covalently bonded atoms to predict experimental $^{13}C$ chemical shifts.[25] MLIP representations of local environments in proteins have also been used to predict chemical shifts.[26] These studies show that MLIP representations learned from energies and forces encode three-dimensional structure relevant to NMR prediction. The EGNN used here also takes interatomic distances as direct inputs during message passing. The Open Molecules 2025 (OMol25) data set[27] was used to train two of the potentials examined here: the equivariant Smooth Energy Network (eSEN)[28] and the Universal Models for Atoms (UMA).[29] We examined how accurately the combination of atomic representations and interatomic distances predicts the shielding constants for molecules larger than those in the NMR training data.

In this study, we extended EGNN-PFP from the prediction of molecular properties to the prediction of shielding constants for individual atoms. The model can use atomic representations from PFP, eSEN, UMA, or MACE-OFF.[30] The EGNN used atomic descriptors as node features to pass information about atomic environments between atoms. The edge features included the distance between two atoms and the similarity between their descriptors. We applied the models trained on QM9NMR to four external data sets and to 17 molecules with 25–136 heavy atoms. For the 17 molecules, we calculated DFT reference shielding constants at the same level of theory used for QM9NMR. We compared the predictions with those of the baseline EGNN without descriptors and with those of NMRNet,[18] which was fine-tuned on the same data split. We also used smooth overlap of atomic positions (SOAP)[31] and atom-centered symmetry functions (ACSF)[32] as descriptors in the same EGNN to examine how the choice of descriptor and molecular size affect the prediction errors.

# 2. Methods

## 2.1. Model Overview

The model predicts the isotropic nuclear shielding $\sigma_i^{\mathrm{iso}}$ of atom $i$. This shielding is the mean of the diagonal elements of the nuclear shielding tensor,

$$\sigma_i^{\mathrm{iso}} = \frac{1}{3}\left(\sigma_{i,xx} + \sigma_{i,yy} + \sigma_{i,zz}\right) \tag{1}$$

where $\sigma_{i,xx}$, $\sigma_{i,yy}$, and $\sigma_{i,zz}$ are the diagonal elements of the nuclear shielding tensor of atom $i$.

We extended EGNN-PFP to predict the shielding of individual atoms and to use atomic representations from different pretrained MLIPs. Figure 1 shows the resulting model, EGNN-MLIP. The MLIP takes the three-dimensional molecular structure as input and, with its parameters fixed, it provides a descriptor for each atom. This descriptor, the element identity, and the geometric features form the node features. The edge features describe the distance between two atoms and the similarity of their descriptors. The EGNN passes messages between atoms connected by an edge. For each atom of the target isotope, the node features in the final layer give the predicted isotropic shielding.

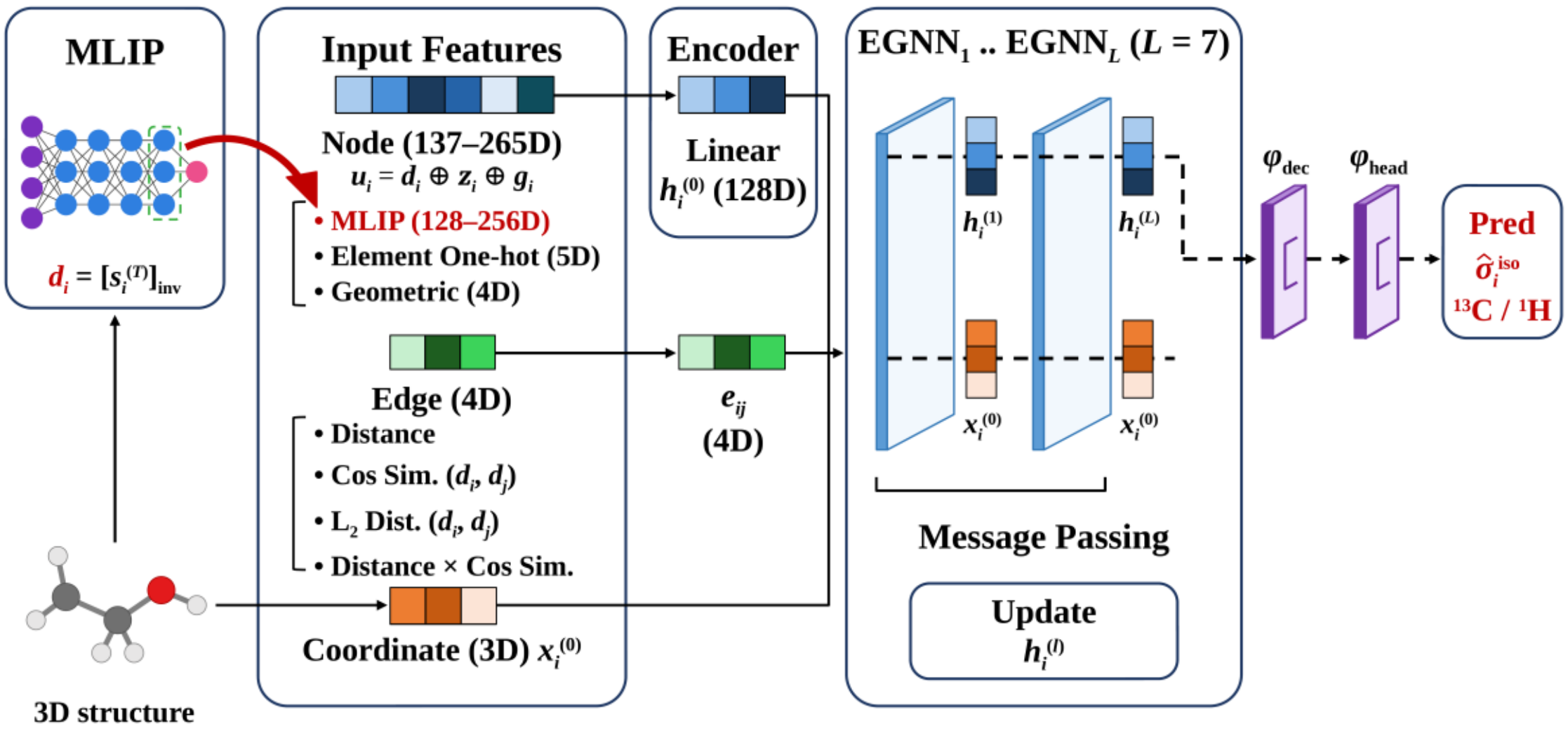

**Figure 1. Architecture of EGNN-MLIP. The pretrained MLIP provides the atomic descriptor $d_i$, and the EGNN predicts the isotropic shielding $\hat{\sigma}_i^{iso}$ of each atom of the target isotope. The MLIP parameters are fixed. The expression shown is for a descriptor taken from the final layer. For MACE-OFF23, the rotationally invariant components from both layers are concatenated.**

## 2.2. Extraction of MLIP Descriptors

The EGNN uses atomic descriptors from four MLIPs based on message-passing GNNs (eSEN, UMA, MACE-OFF, and PFP). The node features of the MLIP and the EGNN are denoted by $\boldsymbol{s}_i^{(t)}$ and $\boldsymbol{h}_i^{(l)}$, respectively.

In each MLIP, atoms are nodes, and edges connect each atom to its neighbors. Each model selects neighbors within its cutoff radius $r_\mathrm{c}$. The node features depend on the element. The eSEN and UMA models used here also include embeddings of the total charge and spin multiplicity of the system. In UMA, the weights for message passing depend on the charge, spin multiplicity, elemental composition of the whole molecule, and calculation task. The task specifies the computational conditions. Starting from the initial node features $\boldsymbol{s}_i^{(0)}$, the model updates the features through $T$ message-passing layers. The update can be written schematically as

$$\boldsymbol{s}_i^{(t+1)} = U^{(t)}\left(\boldsymbol{s}_i^{(t)}, \sum_{j \in \mathcal{N}(i)} M^{(t)}\left(\boldsymbol{s}_i^{(t)}, \boldsymbol{s}_j^{(t)}, \boldsymbol{r}_{ij}\right)\right) \tag{2}$$

where $\mathcal{N}(i)$ is the set of neighbors of atom $i$ selected by the MLIP within $r_\mathrm{c}$, and $\boldsymbol{r}_{ij}$ is the displacement vector from atom $i$ to atom $j$. At layer $t$, $M^{(t)}$ gives the message and $U^{(t)}$ updates the node features. Additional inputs to these functions may include the total charge, spin multiplicity, task, or elemental composition.

The node features differ among MLIPs. Some models include rotationally invariant components as well as vector or tensor components that transform equivariantly under rotation. In models that obtain the energy from the final layer, the node features give an energy contribution $E_i$ for each atom. Their sum is the total energy $E$ of the system,

$$E = \sum_i E_i = \sum_i \varphi_{\mathrm{out}}\left(\boldsymbol{s}_i^{(T)}\right) \tag{3}$$

where $\varphi_{\mathrm{out}}$ is the function that gives the energy contribution of each atom. In an energy-conserving MLIP, the force on an atom is the negative gradient of $E$ with respect to its coordinates. Direct-force models, including the version of eSEN-md used here, predict forces separately from the energy.

MLIPs are trained on total energies and forces from first-principles calculations. The node features used to predict the energy therefore contain information about the structure around each atom. This information passes from one neighbor to the next in successive layers. If the initial features depend only on the individual atom, $T$ layers can carry information to atom $i$ from atoms up to about $Tr_\mathrm{c}$ away. The actual range depends on the initial features and the choice of neighbors.

For each molecular structure, we applied the pretrained MLIP and extracted the rotationally invariant components of the node features used to predict the energy. These components form the descriptor $\boldsymbol{d}_i$ of atom $i$. For a model that obtains the energy from its final layer, the descriptor is

$$\boldsymbol{d}_i = \left[\boldsymbol{s}_i^{(T)}\right]_{\mathrm{inv}} \tag{4}$$

where $[\cdot]_{\mathrm{inv}}$ selects the rotationally invariant components. Models such as MACE-OFF obtain the total energy by summing the contributions from all layers and adding the atomic reference energies. For these models, we concatenated the rotationally invariant components from all layers to form $\boldsymbol{d}_i$.

The MLIP parameters remained fixed during descriptor extraction and EGNN training. For each molecule, we calculated the descriptors $\boldsymbol{d}_i$ once and stored them for training and prediction.

## 2.3. Molecular Graphs and Input Features

For each isotope, $r_{\mathrm{max}}$ was the largest distance between two atoms in the same molecule over its entire training set. All atoms, including hydrogen, were nodes of the EGNN graph. An edge connected two atoms if their separation was at most $r_{\mathrm{max}}$. Thus, $r_{\mathrm{max}}$ defines the EGNN graph, and $r_{\mathrm{c}}$ defines the neighbors within the MLIP. We applied the training-set value of $r_{\mathrm{max}}$ to the validation and evaluation sets. The baseline and all the EGNN models with descriptors used this rule in the main analysis. Section 3 describes an additional baseline with a smaller cutoff.

By construction, each training molecule has a fully connected graph. Nearly all atom pairs in the QM9 validation and test molecules also lie within $r_{\mathrm{max}}$. Thus, for QM9, the graphs are essentially the same as the fully connected graphs used in EGNN-PFP. Atom pairs separated by more than $r_{\mathrm{max}}$ occur mainly in larger molecules. The largest interatomic distance among the 17 large molecules was 31.73 Å (Table S1). Connecting all atom pairs in these molecules added edges longer than any in the training set. This substantially increased the $^1H$ prediction error for some models, so we retained the training-set distance threshold. Figure S1 and Tables S2 and S3 show the results for fully connected graphs.

The input vector $\boldsymbol{u}_i$ of atom $i$ combines the MLIP descriptor, the element encoding, and the geometric features,

$$\boldsymbol{u}_i = \boldsymbol{d}_i \oplus \boldsymbol{z}_i \oplus \boldsymbol{g}_i \tag{5}$$

where $\oplus$ denotes vector concatenation. The vector $\boldsymbol{d}_i$ is the MLIP descriptor defined in Section 2.2, and $\boldsymbol{z}_i$ is a five-dimensional one-hot vector for H, C, N, O, and F. The four components of $\boldsymbol{g}_i$ are the distance to the molecular center of mass, the distance to the nearest atom, the mean distance to all other atoms, and the number of neighbors within 3 Å.

As in EGNN-PFP, each edge has four features: the interatomic distance, the cosine similarity of the two atomic descriptors, the Euclidean ($L_2$) distance between the descriptors, and the product of the interatomic distance and the cosine similarity. The descriptor-free baseline omits $\boldsymbol{d}_i$ from eq 5. It retains the element encoding $\boldsymbol{z}_i$ and geometric features $\boldsymbol{g}_i$ at each node and uses only the interatomic distance at each edge.

## 2.4. Isotropic Shielding of Individual Atoms

A linear layer with no activation function converts the input vector $\boldsymbol{u}_i$ in eq 5 into the initial 128-dimensional node features $\boldsymbol{h}_i^{(0)}$. The EGNN uses the same message-passing layers as EGNN-PFP. The atomic coordinates remain fixed. At each atom, the model weights the incoming messages by attention and takes their mean (Table 1). The other settings follow EGNN-PFP.

For each atom of the target isotope, the EGNN predicts the isotropic shielding from the node features $\boldsymbol{h}_i^{(L)}$ in its final layer $L$,

$$\hat{\sigma}_i^{\mathrm{iso}} = \varphi_{\mathrm{head}}\left(\varphi_{\mathrm{dec}}\left(\boldsymbol{h}_i^{(L)}\right)\right) \tag{6}$$

where $\varphi_{\mathrm{dec}}$ is the node decoder used in the EGNN-PFP and $\varphi_{\mathrm{head}}$ is a multilayer perceptron (MLP) with two layers, as in the EGNN-PFP graph decoder. In the EGNN-PFP, the outputs of $\varphi_{\mathrm{dec}}$ are pooled over all atoms before the graph decoder predicts a molecular property. In the present model, $\varphi_{\mathrm{head}}$ acts separately on the output for each atom to give its shielding.

Separate models were trained for $^{13}C$ and $^{1}H$. The loss is the mean squared error over the set $A$ of target atoms,

$$\mathcal{L} = \frac{1}{|A|} \sum_{i \in A} \left( \hat{\sigma}_i^{\mathrm{iso}} - \sigma_i^{\mathrm{iso}} \right)^2 \tag{7}$$

where $A$ contains all the atoms of the target isotope ($^{13}C$ or $^{1}H$) in a minibatch of molecules, and $|A|$ is the number of these atoms. The quantities $\hat{\sigma}_i^{\mathrm{iso}}$ and $\sigma_i^{\mathrm{iso}}$ are the predicted and reference isotropic shielding values for atom $i$, respectively.

## 3. Computational Details

The training data were the gas-phase isotropic shielding values from QM9NMR.[12] These values were calculated for QM9 molecules with the gauge-including atomic orbital (GIAO) method at the mPW1PW91/6-311+G(2d,p) level. For each isotope, we first excluded molecules that contained no target atoms. We then divided the molecules at random into five folds using seed 42. Three folds were used for training, one for validation, and one for testing. After the split, we excluded from each set any molecule in which a target atom met the prespecified criterion $\sigma_i^{\mathrm{iso}} < -50$ ppm for $^{13}C$ or $\sigma_i^{\mathrm{iso}} < 0$ ppm for $^{1}H$. The training, validation, and test sets contained 78,479, 26,158, and 26,156 molecules for $^{13}C$ and 78,474, 26,158, and 26,157 molecules for $^{1}H$, respectively. The test sets contained 166,056 carbon atoms and 241,139 hydrogen atoms.

We evaluated extrapolation on four external data sets and a set of large molecules for which we calculated reference shielding values. Gupta et al.[12] provided 40drugs (40 molecules), GDB (200 molecules with 10–17 heavy atoms), and 12drugs (12 molecules), and Das and Ramakrishnan[13] provided the pyrimidinone set (208 molecules). After excluding molecules also present in QM9, 38, 200, 12, and 113 molecules remained, respectively. For all four sets, we used the published geometries optimized at the B3LYP/6-31G(2df,p) level. The corresponding gas-phase shielding values were calculated at the same level as in QM9NMR.

Atomic descriptors were obtained from eSEN, UMA, MACE-OFF23, and PFP. For eSEN,[28] we used the direct-force version of eSEN-md trained on OMol25.[27] The model has 10 layers. For each atom, it selects up to 30 neighbors within 6 Å, starting with the nearest. After root-mean-square (RMS) normalization of the final-layer node features, we extracted the rotationally invariant $\ell = 0$ components. This gave a 128-dimensional descriptor. The total charge was set to 0 and the spin multiplicity to 1.

For UMA,[29] we used the uma-s-1p2p1 model with the omol task. This model has four layers and a cutoff radius of 6 Å. As for eSEN-md, the rotationally invariant components of the RMS-normalized final-layer node features gave a 128-dimensional descriptor. We used the total charge of each molecule and set the spin multiplicity to 1.

The small MACE-OFF23 model[30] has two layers and a cutoff radius of 4.5 Å. Each layer has 96 rotationally invariant channels. Concatenating the node features from the two layers gave a 192-dimensional descriptor.

For PFP,[23] we used version 9[33] in PFP-WB97XD mode, which corresponds to the ωB97X-D functional. This gave a 256-dimensional descriptor. All four MLIP descriptors were used as EGNN inputs without standardization.

The descriptor-free EGNN defined in Section 2.3 served as the baseline. For the main comparison, the baseline and the EGNN models with MLIP descriptors used the same graph construction rule and training conditions.

For comparison, we used two local descriptors, SOAP[31] and ACSF,[32] in the same EGNN architecture. Both describe the arrangement of atoms directly and require no MLIP. They were calculated with DScribe[34,35] (version 2.1.2) for the elements H, C, N, O, and F.

The SOAP cutoff radius was 5.0 Å. We standardized the descriptors using atoms from molecules common to the $^{13}C$ and $^{1}H$ training sets. Principal component analysis (PCA) was performed on 400,000 atoms selected at random from these molecules. The first 256 components accounted for 97.6% of the variance and were retained.

The ACSF cutoff radius was 6.0 Å. Eight parameter sets for the radial functions $G^2$ and eight for the angular functions $G^4$ gave a 165-dimensional descriptor. We standardized this using the same atoms as for SOAP. Both isotopes used the same standardization and PCA coefficients for SOAP and the same standardization coefficients for ACSF. These coefficients were also applied to the validation, test, and extrapolation sets. We used the resulting descriptors as node inputs and to calculate the cosine similarity and Euclidean distance for each edge. Table S4 lists the descriptor settings.

To examine the contribution of the geometric features, we also trained and evaluated EGNN-eSEN and the baseline EGNN after removing $\boldsymbol{g}_i$ from the node inputs.

We used two further baselines to examine the effects of restricting the edges and geometric features to nearby atoms. In the first, we connected only atom pairs within 5 Å. The second used the same edges and only two geometric features, the distance to the nearest atom and the number of neighbors within 3 Å. Both models used the interatomic distance as the sole edge feature, as in the main baseline. The second model is referred to as the local baseline (Table S5).

Table 1 gives the architecture and training conditions for the EGNN models. For each isotope ($^{13}C$ and $^{1}H$), every model was trained twice on the same data split, using training seeds 42 and 43. For the main comparison, the largest intramolecular distance in the QM9NMR training set gave the graph cutoff $r_{\text{max}}$, which was 11.86 Å for $^{13}C$ and 12.04 Å for $^{1}H$. The same cutoff for each isotope was applied to its validation, test, and extrapolation sets. Table S1 lists the maximum distances.

**Table 1. Architecture and training conditions of the EGNN models. The baseline used element identity and geometric features at the nodes and only interatomic distance at the edges.**

| Parameter | QM9NMR ($^{13}C$, $^{1}H$) |
| --- | --- |
| Node features | $\boldsymbol{d}_i \oplus \boldsymbol{z}_i \oplus \boldsymbol{g}_i$ |
| Edge feature dimension | 4 (baseline: 1) |
| Graph | Pairs within $r_{\text{max}}$ (fully connected for the training molecules) |
| Message aggregation | Mean (with attention) |
| Coordinate update | OFF |
| Readout | Each atom |
| Hidden dimension | 128 |
| EGNN layers | 7 |
| Target normalization | None |
| Optimizer | Adam (weight decay $10^{-8}$) |
| Initial learning rate | $5 \times 10^{-4}$ |
| Learning rate scheduler | Cosine annealing ($\eta_{\text{min}} = 10^{-7}$) |
| Gradient clipping | 1.0 |
| Batch size | 32 |
| Epochs | 500 |
| Loss function | MSE |
| Model selection | Lowest validation MAE |

We trained NMRNet[18] as a reference model with a different architecture. This model used the same QM9NMR molecules and the same training, validation, and test sets as the EGNN models. Starting from Uni-Mol weights pretrained on molecular structures,[36] we fine-tuned all the layers separately for $^{13}C$ and $^{1}H$. Each model was trained twice, using seeds 42 and 43. For each run, we selected the epoch with the lowest mean absolute error (MAE) on the validation set. Table S6 gives the training conditions.

Reference isotropic shielding values were calculated for 17 molecules with 25–136 heavy atoms to test extrapolation beyond the size of the training molecules. Table 2 lists the molecules and their atom counts. We used Gaussian 16 Revision A.03[37] to optimize each geometry first at the B3LYP-D3(BJ)/6-31G* level[38] and then at the B3LYP-D3(BJ)/6-31G(2df,p) level. The QM9 geometries[39] were optimized at the B3LYP/6-31G(2df,p) level. Our final optimization included the D3(BJ) dispersion correction. We confirmed that the bond connectivity of each molecule was the same before and after optimization. For the optimized geometries, gas-phase GIAO shielding values were calculated at the mPW1PW91/6-311+G(2d,p) level used for QM9NMR.

**Table 2. Atom counts of the 17 large molecules used to evaluate extrapolation.**

| Molecule | Atoms | Heavy atoms | $^{13}C$ atoms | $^{1}H$ atoms |
| --- | --- | --- | --- | --- |
| Strychnine | 47 | 25 | 21 | 22 |
| Nirmatrelvir | 67 | 35 | 23 | 32 |
| Sotorasib | 71 | 41 | 30 | 30 |
| Atorvastatin | 76 | 41 | 33 | 35 |
| Erythromycin | 118 | 51 | 37 | 67 |
| Paclitaxel | 113 | 62 | 47 | 51 |
| 4CzIPN | 94 | 62 | 56 | 32 |
| Rapamycin | 144 | 65 | 51 | 79 |
| β-Cyclodextrin | 147 | 77 | 42 | 70 |
| Cucurbit[7]uril | 126 | 84 | 42 | 42 |
| γ-Cyclodextrin | 168 | 88 | 48 | 80 |
| Valinomycin | 168 | 78 | 54 | 90 |
| Cyclosporin A | 196 | 85 | 62 | 111 |
| Gramicidin A | 276 | 136 | 99 | 140 |
| Zervamicin IIB | 270 | 131 | 90 | 139 |
| Trichotoxin A50E | 255 | 119 | 78 | 136 |
| Chrysospermin C | 278 | 136 | 91 | 142 |

For each isotope, the prediction accuracy was evaluated using the MAE and the coefficient of determination ($R^2$). For the QM9NMR test set and each of the four external data sets, we calculated both metrics over all target atoms in that set. For the EGNN models and NMRNet, we report the mean MAE ± sample standard deviation over the two training seeds (42 and 43) and the mean coefficient of determination over the same seeds. For the 17 large molecules, we calculated the MAE and $R^2$ for each molecule using its target atoms. For these molecules, each reported metric is the mean over the two training seeds for the corresponding EGNN model or NMRNet.

## 4. Results and Discussion

### 4.1. Prediction Accuracy on the QM9NMR Test Set

Table 3 lists the MAE and $R^2$ values for the QM9NMR test set with the baseline EGNN, EGNNs with SOAP or ACSF descriptors, and EGNNs with MLIP descriptors. NMRNet was fine-tuned on the same data split and is included for comparison. The MAE is given as the mean ± sample standard deviation for two training runs with seeds 42 and 43. The $R^2$ values are the means for the same two runs. Boldface indicates the best value in each column. The comparison with SOAP and ACSF shows how the choice of local descriptor affects prediction accuracy.

The baseline MAE was 0.589 ± 0.003 ppm for $^{13}C$ and 0.0508 ± 0.0018 ppm for $^{1}H$. The corresponding MAEs for EGNN-SOAP were 0.820 ± 0.004 ppm and 0.0604 ± 0.0004 ppm, and those for EGNN-ACSF were 0.709 ± 0.002 ppm and 0.0530 ± 0.0020 ppm. Both descriptors increased the MAE for both nuclei. SOAP and ACSF describe local atomic arrangements and may therefore contain information that the EGNN already obtains from interatomic distances. This overlap, together with the greater number of input features, may have affected the training.

All four MLIP descriptors reduced the MAE for both nuclei relative to the baseline. The $^{13}C$ MAE was 0.543 ± 0.005 ppm for PFP, 0.533 ± 0.001 ppm for MACE-OFF, 0.478 ± 0.007 ppm for UMA, and 0.426 ± 0.003 ppm for eSEN. The corresponding $^{1}H$ values were 0.0457 ± 0.0009, 0.0429 ± 0.0017, 0.0394 ± 0.0013, and 0.0349 ± 0.0001 ppm. Thus, eSEN gave the lowest MAE among the EGNN models for both nuclei. In each case, the reduction from the baseline exceeded the variation between the two training runs. Like SOAP and ACSF, the MLIP descriptors are calculated from atomic positions and elemental identities. The results suggest that pretraining on energies and forces gives the EGNN information about the atomic environment that is useful for predicting shielding constants.

As shown in Table 3, NMRNet gave the lowest MAE for both nuclei, 0.358 ± 0.002 ppm for $^{13}C$ and 0.0277 ± 0.0001 ppm for $^{1}H$. For $^{13}C$, $R^2$ was at least 0.999 for all models. For $^{1}H$, it was at least 0.997, except for EGNN-PFP, which gave 0.9802. The ranking by $R^2$ differed from that by MAE. For $^{13}C$, EGNN-UMA and NMRNet gave the same highest $R^2$ value at the precision shown (0.9998), whereas EGNN-eSEN gave the highest $R^2$ value (0.9992) for $^{1}H$.

**Table 3. MAE (ppm) and $R^2$ on the QM9NMR test set.**

| Model | $^{13}C$ | | $^{1}H$ | |
| --- | --- | --- | --- | --- |
| | MAE | $R^2$ | MAE | $R^2$ |
| EGNN | 0.589 ± 0.003 | 0.9997 | 0.0508 ± 0.0018 | 0.9982 |
| EGNN-SOAP | 0.820 ± 0.004 | 0.9993 | 0.0604 ± 0.0004 | 0.9975 |
| EGNN-ACSF | 0.709 ± 0.002 | 0.9995 | 0.0530 ± 0.0020 | 0.9981 |
| EGNN-UMA | 0.478 ± 0.007 | **0.9998** | 0.0394 ± 0.0013 | 0.9991 |
| EGNN-MACE-OFF | 0.533 ± 0.001 | 0.9997 | 0.0429 ± 0.0017 | 0.9988 |
| EGNN-PFP | 0.543 ± 0.005 | 0.9997 | 0.0457 ± 0.0009 | 0.9802 |
| EGNN-eSEN | 0.426 ± 0.003 | 0.9997 | 0.0349 ± 0.0001 | **0.9992** |
| NMRNet | **0.358 ± 0.002** | **0.9998** | **0.0277 ± 0.0001** | 0.9988 |

## 4.2. Extrapolation to External Data Sets

Table 4 compares the baseline EGNN, EGNN-SOAP, EGNN-eSEN, and NMRNet on four external data sets. Here, extrapolation is assessed relative to QM9NMR, the source of the shielding values used for training. The pyrimidinone and 40drugs sets contained 95 and 2 molecules, respectively, that also occurred in QM9. After these molecules were excluded, the errors were calculated over all atoms of the target element in each set. EGNN-eSEN gave the lowest $^{13}C$ MAE among the models with MLIP descriptors, and NMRNet served as a reference. The results for the two training runs are reported as in Table 3.

For $^{13}C$, the baseline MAE was 1.12 ± 0.07 ppm for the pyrimidinone set, the molecules of which are similar in size to those in QM9. The baseline error increased to 2.82 ± 0.41 ppm for 40drugs, 5.14 ± 2.92 ppm for GDB, and 16.33 ± 8.08 ppm for 12drugs, which contains drug molecules larger than those in QM9. EGNN-eSEN reduced these errors to 0.68 ± 0.06, 1.10 ± 0.02, 1.15 ± 0.01, and 1.69 ± 0.04 ppm, respectively. For 12drugs, $R^2$ increased from 0.7510 for the baseline to 0.9981 for EGNN-eSEN. For GDB, the corresponding values were 0.9439 and 0.9990. EGNN-SOAP gave a larger MAE than the baseline on the pyrimidinone set and 40drugs and a smaller MAE on GDB and 12drugs. Its MAE exceeded that of EGNN-eSEN on all four sets, reaching 5.14 ± 0.34 ppm on 12drugs. Among the MLIP descriptors, UMA gave the second-lowest $^{13}C$ MAE on all four sets (Table S7).

For GDB and 12drugs, the $^{13}C$ MAE of the baseline varied considerably between the two training runs. For EGNN-eSEN, the sample standard deviation was at most 0.06 ppm on each of the four sets. Figure S2 compares the relative reduction in MAE across the four external sets and the 17 large molecules discussed below. For each molecule, the MAE of each model was first averaged over the two runs. The ratio of the baseline MAE to the EGNN-eSEN MAE tended to increase with the number of heavy atoms.

For $^{1}H$, EGNN-eSEN gave a lower MAE than the baseline EGNN and EGNN-SOAP on all four sets. The MAE ranged from 0.053 to 0.279 ppm for EGNN-eSEN and from 0.087 to 0.479 ppm for the baseline. Compared with NMRNet, EGNN-eSEN gave a lower MAE on all four sets for $^{13}C$ and on the pyrimidinone set, 40drugs, and GDB for $^{1}H$. NMRNet gave the lower $^{1}H$ MAE on 12drugs. Among the four MLIP descriptors, eSEN gave the lowest mean $^{1}H$ MAE on 40drugs and GDB, UMA on the pyrimidinone set, and MACE-OFF on 12drugs (Tables 4 and S7).

**Table 4. MAE (ppm) and $R^2$ on the external data sets. Boldface indicates the best value among the four models shown for each data set. Results for the remaining models are given in Table S7.**

| Test set | Model | $^{13}C$ | | $^{1}H$ | |
| --- | --- | --- | --- | --- | --- |
| | | MAE | $R^2$ | MAE | $R^2$ |
| Pyrimidinone | EGNN | 1.12 ± 0.07 | 0.9991 | 0.087 ± 0.002 | 0.9963 |
| | EGNN-SOAP | 2.35 ± 0.01 | 0.9960 | 0.163 ± 0.018 | 0.9853 |
| | EGNN-eSEN | **0.68 ± 0.06** | **0.9997** | **0.053 ± 0.005** | **0.9986** |
| | NMRNet | 1.08 ± 0.05 | 0.9990 | 0.092 ± 0.001 | 0.9954 |
| 40drugs | EGNN | 2.82 ± 0.41 | 0.9945 | 0.226 ± 0.008 | 0.9755 |
| | EGNN-SOAP | 3.45 ± 0.33 | 0.9851 | 0.255 ± 0.005 | 0.9603 |
| | EGNN-eSEN | **1.10 ± 0.02** | **0.9992** | **0.135 ± 0.010** | **0.9920** |
| | NMRNet | 1.86 ± 0.05 | 0.9963 | 0.174 ± 0.005 | 0.9740 |
| GDB | EGNN | 5.14 ± 2.92 | 0.9439 | 0.211 ± 0.000 | 0.9750 |
| | EGNN-SOAP | 3.18 ± 0.02 | 0.9850 | 0.208 ± 0.005 | 0.9701 |
| | EGNN-eSEN | **1.15 ± 0.01** | **0.9990** | **0.114 ± 0.001** | **0.9937** |
| | NMRNet | 1.78 ± 0.08 | 0.9969 | 0.130 ± 0.003 | 0.9883 |
| 12drugs | EGNN | 16.33 ± 8.08 | 0.7510 | 0.479 ± 0.031 | 0.9358 |
| | EGNN-SOAP | 5.14 ± 0.34 | 0.9788 | 0.367 ± 0.004 | 0.9536 |
| | EGNN-eSEN | **1.69 ± 0.04** | **0.9981** | 0.279 ± 0.022 | 0.9780 |
| | NMRNet | 3.18 ± 0.17 | 0.9907 | **0.253 ± 0.011** | **0.9813** |

The predictions averaged over two training runs against the DFT reference for each $^{13}C$ atom (panel a) and $^{1}H$ atom (panel b) in the four external sets are plotted in Figure 2, where the baseline EGNN is shown in orange and EGNN-eSEN in light blue. Points below the dashed diagonal indicate underestimated shielding.

For many $^{13}C$ atoms with reference shielding constants of 100–170 ppm, the baseline predictions fell well below the reference. This range includes the shielding constants of $sp^3$ carbons. The EGNN-eSEN predictions remained close to the diagonal in this range, showing that the lower MAEs in Table 4 were accompanied by a reduction in large underestimates. For $^1H$, the EGNN-eSEN predictions also tended to lie closer to the diagonal and showed less scatter than the baseline predictions.

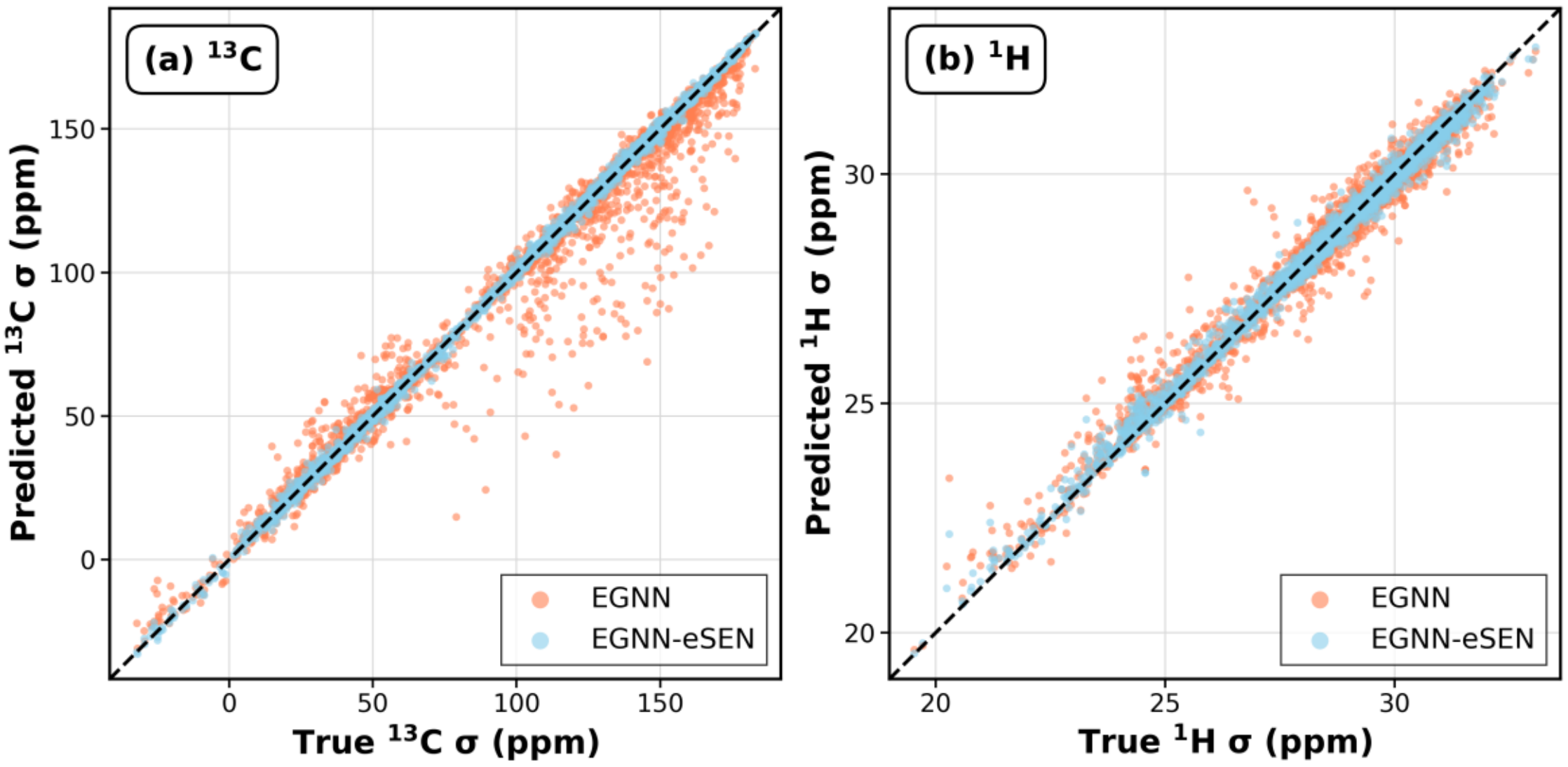

**Figure 2. Predicted and DFT reference isotropic shielding constants for (a) $^{13}C$ and (b) $^1H$ in the four external data sets. Each point represents one atom. Predicted values are averaged over the two training runs. Orange and light blue denote the baseline EGNN and EGNN-eSEN, respectively. The dashed line indicates equality between the predicted and reference values.**

The present and published models trained on approximately 100,000 carbon atoms are compared in Table 5. For the present models, whole molecules were drawn at random from the $^{13}C$ training set described in Section 3 until the cumulative carbon count first reached or exceeded 100,000. We also sampled 5,000 molecules at random from the validation set. Sampling used the training seed for each run (42 or 43), giving different training and validation subsets. Both runs used the full QM9NMR test set described in Section 3. The published models all used kernel ridge regression (KRR). Their inputs were atomic environment descriptors, including Faber–Christensen–Huang–Lilienfeld (FCHL),[12] aSLATM(0),[13] and aBoB-RBF(4),[13] or atomic representations extracted from M3GNet[19] and MACE-OFF23-small.[19]

The MAE and $R^2$ values for the QM9NMR test set, 40drugs, and 12drugs are listed in Table 5. The results of the present models are reported as in Table 3. Here, the sample standard deviation of the MAE reflects differences in both the initial model parameters and the molecules sampled for training and validation. The other values are taken from the respective studies. To match the published comparisons,[12,19] all molecules in the 40drugs and 12drugs sets were included. Thus, 40drugs contained 40 molecules with 381 carbon atoms, including the two molecules excluded from Table 4. The 12drugs set contained the same 12 molecules and 182 carbon atoms as in Table 4.

Of the published models in Table 5, aBoB-RBF(4) gave the lowest MAE on the QM9NMR test set (1.69 ppm). The MAEs of EGNN-eSEN were $0.838 \pm 0.001$ ppm for QM9NMR, $1.37 \pm 0.04$ ppm for 40drugs, and $2.13 \pm 0.01$ ppm for 12drugs. Each was lower than all the published values listed for that set. The baseline EGNN also gave a lower MAE on QM9NMR ($1.33 \pm 0.03$ ppm) than the published models. For 40drugs and 12drugs, however, its MAEs increased to $4.66 \pm 0.47$ and $19.1 \pm 0.6$ ppm, respectively, exceeding the published values.

The aSLATM(0) and aBoB-RBF(4) models[13] used PM7 geometries, whereas the present models used DFT geometries. The MAEs of these two published models were reported for chemical shifts. Because each shift was obtained by subtracting the shielding constant from the same tetramethylsilane reference, the absolute errors are the same for chemical shifts and shielding constants. The published studies used 50,000 carbon atoms selected at random from QM9NMR for testing. With this atom-level split, different atoms of the same molecule can appear in the training and test sets. In the present study, QM9NMR was split by molecule, so the training and test sets contained different molecules. The published MACE-OFF23-small model[19] used a 96-dimensional representation from the first layer, whereas the present model used a 192-dimensional descriptor obtained by concatenating the representations from two layers. The values in Table 5 therefore compare the prediction methods as a whole, with differences in input geometries, data splits, descriptors, and regression models.

**Table 5. $^{13}C$ MAE (ppm) and $R^2$ for models trained on approximately 100,000 carbon atoms.**

| Model | QM9NMR | | 40drugs | | 12drugs | |
|---|---|---|---|---|---|---|
| | MAE | $R^2$ | MAE | $R^2$ | MAE | $R^2$ |
| FCHL[12] | 1.88 | — | 3.7 | — | 4.2 | — |
| M3GNet[19] | 2.28 | — | 3.46 | — | 4.21 | — |
| MACE-OFF23-small[19] | 1.87 | — | 2.83 | — | 3.85 | — |
| aSLATM(0)[13] | 1.70 | — | 2.77 | — | 3.51 | — |
| aBoB-RBF(4)[13] | 1.69 | — | 2.80 | — | 3.43 | — |
| EGNN (this work) | 1.33 ± 0.03 | 0.9936 | 4.66 ± 0.47 | 0.9808 | 19.1 ± 0.6 | 0.7507 |
| EGNN-eSEN (this work) | **0.838 ± 0.001** | **0.9992** | **1.37 ± 0.04** | **0.9987** | **2.13 ± 0.01** | **0.9971** |

### 4.3. Extrapolation to Large Molecules Containing 25–136 Heavy Atoms

Figure 3 plots per-molecule MAE on a logarithmic scale against the number of heavy atoms for the 17 molecules in Table 2 (25–136 heavy atoms). Panels a and b show the $^{13}C$ and $^{1}H$ results, respectively. Orange and light-blue circles denote the baseline EGNN and EGNN-eSEN. Yellow diamonds, green squares, purple triangles, and black stars denote EGNN-UMA, EGNN-MACE-OFF, EGNN-PFP, and NMRNet, respectively. Each point represents the mean MAE for two training runs, and the ends of each error bar give the values for the individual runs. Points for the same molecule are offset horizontally for clarity. The values are listed in Tables S2 and S3 for the EGNN models and in Table S8 for NMRNet.

For $^{13}C$, the per-molecule MAE ranged from 34.5 to 327 ppm for the baseline EGNN and from 1.7 to 20.4 ppm for EGNN-eSEN. EGNN-eSEN reduced the MAE for all 17 molecules. For 14 molecules, including gramicidin A (136 heavy atoms), the EGNN-eSEN MAE was between 1.7 and 5.9 ppm. The three largest errors occurred in peptaibols, which contain 119–136 heavy atoms and are rich in α-aminoisobutyric acid residues. For these molecules, the MAEs ranged from 6.7 to 10.8 ppm with seed 42 and from 18 to 30 ppm with seed 43 (Figure 3a). Their larger errors compared with gramicidin A at similar heavy-atom counts suggest that the molecular structure also affects the extrapolation.

For all 17 molecules, the per-molecule $^{13}C$ $R^2$ averaged over the two runs was negative for the baseline EGNN and positive for EGNN-eSEN (Table S9). The $^{13}C$ MAE of the local baseline described in Section 3 varied considerably between runs. Averaged over the two runs, the MAE of EGNN-eSEN was lower than that of the local baseline for every molecule (Table S5). In the comparison with the baseline EGNN, the graph and geometric features were held fixed when the descriptors were added. The local baseline also differs from EGNN-eSEN in its edge distance cutoff and geometric features.

Removing the geometric features from the node inputs and retraining EGNN-eSEN had little effect on the $^{13}C$ MAE for the QM9NMR test set. For the three peptaibols, removing these features reduced the difference between the two training runs. For some other large molecules, however, it increased the MAE (Table S10).

For $^{1}H$, EGNN-eSEN also reduced the MAE for all 17 molecules. The MAE ranged from 1.00 to 4.77 ppm for the baseline EGNN and from 0.25 to 1.48 ppm for EGNN-eSEN. Table S11 lists the per-molecule coefficients of determination. The local baseline gave a lower $^{1}H$ MAE than EGNN-eSEN for 11 of the 17 molecules. Removing the geometric features from the EGNN-eSEN node inputs increased the $^{1}H$ MAE for 15 of the 17 molecules (Tables S5 and S10). Thus, the improvement over the local baseline was more limited for $^{1}H$ than for $^{13}C$. These results suggest that the choice of graph and geometric features, as well as the descriptor, affects the accuracy of the $^{1}H$ prediction.

For $^{13}C$, EGNN-eSEN gave a lower MAE than NMRNet for 11 of the 17 molecules, although the difference was small in some cases. NMRNet gave the lower MAE for the remaining six molecules, including the three peptaibols. For $^{1}H$, the MAE of NMRNet was lower than that of EGNN-eSEN for 13 of the 17 molecules (Table S8).

For $^{13}C$, UMA and MACE-OFF reduced the MAE relative to the baseline EGNN for all 17 molecules, and PFP reduced it for 16. Among the four MLIP descriptors in Figure 3, the unrounded $^{13}C$ MAE was lowest for eSEN in 14 molecules, UMA in 2, and MACE-OFF in 1. For $^{1}H$, eSEN also gave the lowest MAE for 14 molecules.

For EGNN-PFP, large errors for individual atoms increased the per-molecule MAE in some cases. For the cyclodextrins, gramicidin A, and the peptaibols, the $^{1}H$ MAE ranged from 12 to 66 ppm with seed 43 (Figure 3b). The $^{1}H$ MAE averaged over both runs was lower than that of the baseline for only seven molecules. For $^{13}C$, the MAEs for atorvastatin and cucurbit[7]uril exceeded 100 ppm with seed 42.

For EGNN-ACSF, the MAE exceeded that of the baseline for both nuclei on all four external sets (Tables 4 and S7). For the 17 large molecules, the $^{1}H$ errors remained large even after edges longer than the maximum interatomic distance in the training set were excluded (Table S3). For each descriptor component, the minimum and maximum values in the $^{13}C$ training set in Section 3 were determined separately for each element using all atoms in that set. The SOAP values were taken after principal component analysis and the ACSF values after standardization. In the 17 large molecules, the fraction of carbon atoms with at least one component outside its training range was 0.77% for SOAP and 85.95% for ACSF. The corresponding fractions for hydrogen atoms were 9.63% and 66.33% (Table S12).

SOAP also reduced the $^{13}C$ MAE relative to the baseline EGNN for all 17 molecules. For $^{13}C$, eSEN and UMA each gave a lower MAE than SOAP for 14 molecules, MACE-OFF for 13, and PFP for 8. For $^{1}H$, eSEN gave a lower MAE than SOAP for most molecules, whereas UMA and PFP did so for fewer molecules. The $^{1}H$ accuracy of SOAP was comparable to that of UMA and MACE-OFF. The results for SOAP show that local descriptors obtained without pretraining can also reduce errors in $^{13}C$ shielding predictions for large molecules. The advantage of using pretrained MLIP representations depended on the descriptor and nucleus and was more consistent for $^{13}C$.

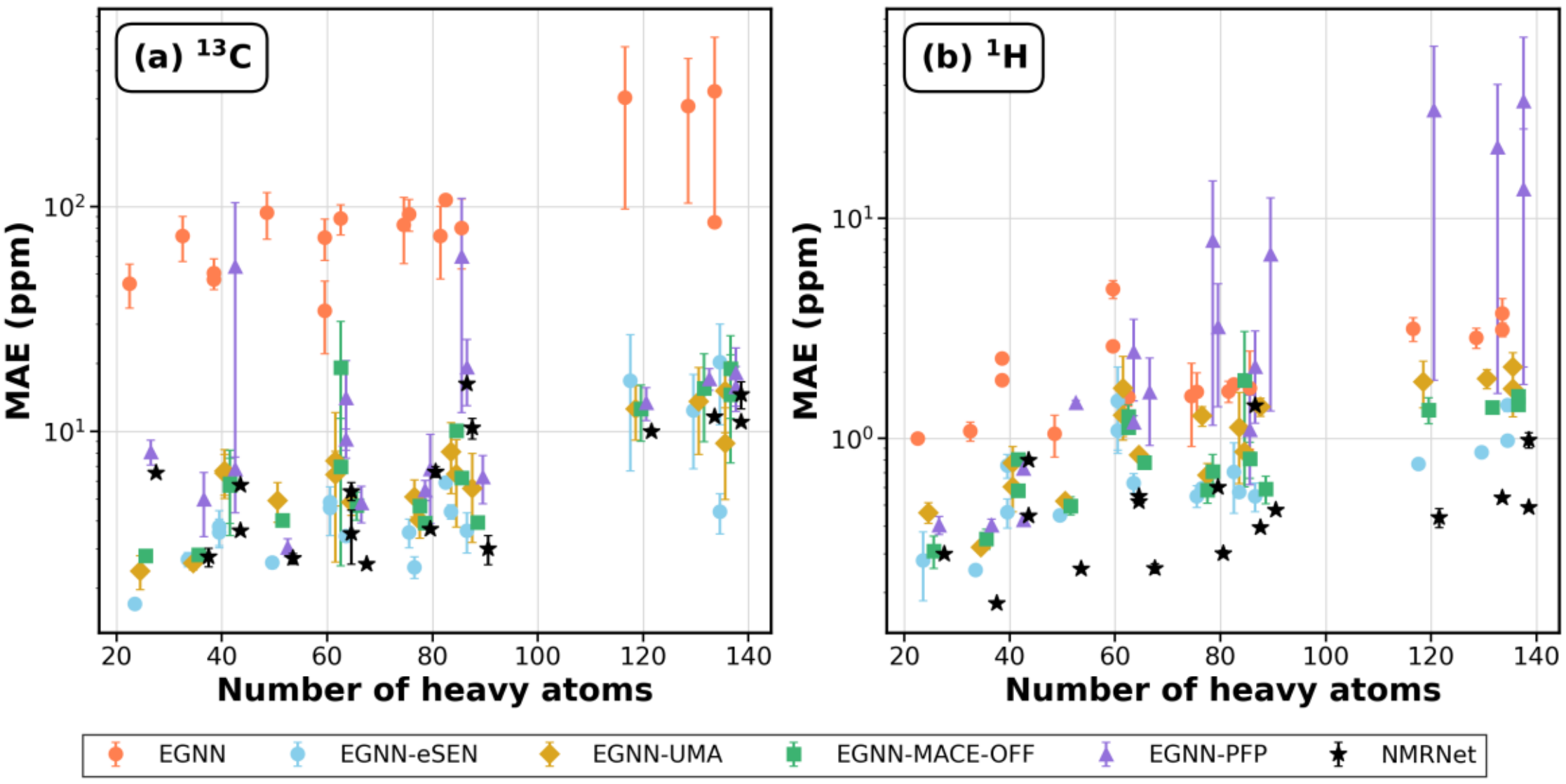

**Figure 3. Per-molecule MAE as a function of the number of heavy atoms for (a) $^{13}C$ and (b) $^{1}H$ in the 17 large molecules. Symbols denote the mean MAE for two training runs, and the ends of each error bar give the two individual values. The vertical axis is logarithmic. For the EGNN models, atom pairs were connected if their separation was at most the maximum interatomic distance in the training set for the target nucleus. Figure S1 shows the results for fully connected graphs.**

## 5. Conclusions

We developed EGNN-MLIP to predict NMR shielding constants for individual atoms. With the MLIP parameters fixed, we used atomic descriptors as node features and similarities and distances between pairs of descriptors as edge features. On the QM9NMR test set, all four MLIP descriptors reduced the MAE for both nuclei relative to the baseline EGNN, and eSEN gave the lowest MAE among the EGNN models. On each of the four external sets, EGNN-eSEN also gave a lower MAE than the baseline for both nuclei. Across these sets and the 17 large molecules, the relative reduction in $^{13}C$ MAE tended to increase with the number of heavy atoms.

For all 17 large molecules, the $^{13}C$ MAE averaged over the two training runs was lower for EGNN-eSEN than for the local baseline, in which the graph edges and geometric features were restricted to neighboring atoms. SOAP, a local descriptor calculated without pretraining, also reduced the $^{13}C$ MAE relative to the baseline EGNN. For most molecules, eSEN, UMA, and MACE-OFF each gave a lower $^{13}C$ MAE than SOAP. Of the four MLIP descriptors, eSEN gave the lowest MAE for the largest number of molecules for each nucleus. The gain over SOAP depended on the MLIP and the nucleus.

The $^{13}C$ MAE of EGNN-eSEN was below 6 ppm for 14 molecules, including gramicidin A (136 heavy atoms). For the three peptaibols of comparable size, the MAEs were larger and depended on the training seed. This difference suggests that molecular structure as well as size affects the accuracy of the extrapolation. Removing the geometric features from the node inputs reduced the difference between runs for the peptaibols, but retraining without these features increased the MAE for some other molecules.

For $^{1}H$, EGNN-eSEN gave a lower MAE than the baseline EGNN for all 17 large molecules. The local baseline gave a lower $^{1}H$ MAE than EGNN-eSEN for 11 of the 17 molecules, and removing the geometric features from EGNN-eSEN increased the error for 15. These comparisons indicate that graph construction and geometric features also influence $^{1}H$ prediction.

Atomic representations learned from energies and forces improved shielding predictions for molecules larger than those used to train the EGNN, most consistently for $^{13}C$.

## Data and Software Availability

We plan to make the code for training and evaluating EGNN-MLIP available at https://github.com/cheminfo-waseda/EGNN-MLIP-NMR. The data/large17 directory will contain the optimized geometries of the 17 large molecules and the isotropic shielding constants calculated for each atom. We will also provide scripts for extracting descriptors from eSEN, UMA, and MACE-OFF. PFP requires a Matlantis license, and the PFP descriptor extraction script will not be distributed. QM9NMR and the four external data sets are available from the original authors[12,13] at https://moldis-group.github.io/qm9nmr/. We trained NMRNet using the code from the original study[18]

(https://github.com/Colin-Jay/NMRNet).

## Supporting Information

Comparison of fully connected graphs and graphs with a distance cutoff, settings for the descriptors and NMRNet training, prediction results for the external data sets and the 17 large molecules, effects of restricting graph edges and changing geometric features, and fractions of atoms with at least one descriptor component outside its training range (Figures S1 and S2 and Tables S1–S12) (PDF).

## Notes

Y.N. and Y.T. are employees of ENEOS Holdings, Inc., whose group company co-developed PFP, one of the potentials evaluated in this study. The other authors declare no competing financial interest.

## Acknowledgments

The calculations were performed using the facilities of the Research Center for Computational Science, Okazaki, Japan (project 26-IMS-C354).

We used ChatGPT (OpenAI) and Claude (Anthropic) to help edit the text and write the code. The authors checked all content prepared with this assistance and take responsibility for the manuscript.

## References

(1) Ditchfield, R. Self-Consistent Perturbation Theory of Diamagnetism: I. A Gauge-Invariant LCAO Method for N.M.R. Chemical Shifts. *Mol. Phys.* **1974**, *27*, 789–807. https://doi.org/10.1080/00268977400100711.

(2) Wolinski, K.; Hinton, J. F.; Pulay, P. Efficient Implementation of the Gauge-Independent Atomic Orbital Method for NMR Chemical Shift Calculations. *J. Am. Chem. Soc.* **1990**, *112*, 8251–8260. https://doi.org/10.1021/ja00179a005.

(3) Cheeseman, J. R.; Trucks, G. W.; Keith, T. A.; Frisch, M. J. A Comparison of Models for Calculating Nuclear Magnetic Resonance Shielding Tensors. *J. Chem. Phys.* **1996**, *104*, 5497–5509. https://doi.org/10.1063/1.471789.

(4) Lodewyk, M. W.; Siebert, M. R.; Tantillo, D. J. Computational Prediction of $^{1}H$ and $^{13}C$ Chemical Shifts: A Useful Tool for Natural Product, Mechanistic, and Synthetic Organic Chemistry. *Chem. Rev.* **2012**, *112*, 1839–1862. https://doi.org/10.1021/cr200106v.

(5) Smith, S. G.; Goodman, J. M. Assigning Stereochemistry to Single Diastereoisomers by GIAO NMR Calculation: The DP4 Probability. *J. Am. Chem. Soc.* **2010**, *132*, 12946–12959. https://doi.org/10.1021/ja105035r.

(6) Grimblat, N.; Zanardi, M. M.; Sarotti, A. M. Beyond DP4: An Improved Probability for the Stereochemical Assignment of Isomeric Compounds Using Quantum Chemical Calculations of NMR Shifts. *J. Org. Chem.* **2015**, *80*, 12526–12534. https://doi.org/10.1021/acs.joc.5b02396.

(7) Kussmann, J.; Ochsenfeld, C. Linear-Scaling Method for Calculating Nuclear Magnetic Resonance Chemical Shifts Using Gauge-Including Atomic Orbitals within Hartree-Fock and Density-Functional Theory. *J. Chem. Phys.* **2007**, *127*, 054103. https://doi.org/10.1063/1.2749509.

(8) Jonas, E.; Kuhn, S.; Schlörer, N. Prediction of Chemical Shift in NMR: A Review. *Magn. Reson. Chem.* **2022**, *60*, 1021–1031. https://doi.org/10.1002/mrc.5234.

(9) Rupp, M.; Ramakrishnan, R.; von Lilienfeld, O. A. Machine Learning for Quantum Mechanical Properties of Atoms in Molecules. *J. Phys. Chem. Lett.* **2015**, *6*, 3309–3313. https://doi.org/10.1021/acs.jpclett.5b01456.

(10) Paruzzo, F. M.; Hofstetter, A.; Musil, F.; De, S.; Ceriotti, M.; Emsley, L. Chemical Shifts in Molecular Solids by Machine Learning. *Nat. Commun.* **2018**, *9*, 4501. https://doi.org/10.1038/s41467-018-06972-x.

(11) Gerrard, W.; Bratholm, L. A.; Packer, M. J.; Mulholland, A. J.; Glowacki, D. R.; Butts, C. P. IMPRESSION – Prediction of NMR Parameters for 3-Dimensional Chemical Structures Using Machine Learning with Near Quantum Chemical Accuracy. *Chem. Sci.* **2020**, *11*, 508–515. https://doi.org/10.1039/C9SC03854J.

(12) Gupta, A.; Chakraborty, S.; Ramakrishnan, R. Revving up $^{13}C$ NMR Shielding Predictions across Chemical Space: Benchmarks for Atoms-in-Molecules Kernel Machine Learning with New Data for 134 Kilo Molecules. *Mach. Learn.: Sci. Technol.* **2021**, *2*, 035010. https://doi.org/10.1088/2632-2153/abe347.

(13) Das, S.; Ramakrishnan, R. Enhancing NMR Shielding Predictions of Atoms-in-Molecules Machine Learning Models with Neighborhood-Informed Representations. *J. Chem. Phys.* **2026**, *164*, 044106. https://doi.org/10.1063/5.0306349.

(14) Kuhn, S.; Schlörer, N. E. Facilitating Quality Control for Spectra Assignments of Small Organic Molecules: nmrshiftdb2 – A Free In-House NMR Database with Integrated LIMS for Academic Service Laboratories. *Magn. Reson. Chem.* **2015**, *53*, 582–589. https://doi.org/10.1002/mrc.4263.

(15) Jonas, E.; Kuhn, S. Rapid Prediction of NMR Spectral Properties with Quantified Uncertainty. *J. Cheminf.* **2019**, *11*, 50. https://doi.org/10.1186/s13321-019-0374-3.

(16) Kwon, Y.; Lee, D.; Choi, Y.-S.; Kang, M.; Kang, S. Neural Message Passing for NMR Chemical Shift Prediction. *J. Chem. Inf. Model.* **2020**, *60*, 2024–2030. https://doi.org/10.1021/acs.jcim.0c00195.

(17) Guan, Y.; Shree Sowndarya, S. V.; Gallegos, L. C.; St. John, P. C.; Paton, R. S. Real-Time Prediction of $^1H$ and $^{13}C$ Chemical Shifts with DFT Accuracy Using a 3D Graph Neural Network. *Chem. Sci.* **2021**, *12*, 12012–12026. https://doi.org/10.1039/D1SC03343C.

(18) Xu, F.; Guo, W.; Wang, F.; Yao, L.; Wang, H.; Tang, F.; Gao, Z.; Zhang, L.; E, W.; Tian, Z.-Q.; Cheng, J. Toward a Unified Benchmark and Framework for Deep Learning-Based Prediction of Nuclear Magnetic Resonance Chemical Shifts. *Nat. Comput. Sci.* **2025**, *5*, 292–300. https://doi.org/10.1038/s43588-025-00783-z.

(19) Shiota, T.; Ishihara, K.; Mizukami, W. Universal Neural Network Potentials as Descriptors: Towards Scalable Chemical Property Prediction Using Quantum and Classical Computers. *Digital Discovery* **2024**, *3*, 1714–1728. https://doi.org/10.1039/D4DD00098F.

(20) Yehudai, G.; Fetaya, E.; Meirom, E.; Chechik, G.; Maron, H. From Local Structures to Size Generalization in Graph Neural Networks. *Proc. Mach. Learn. Res.* **2021**, *139*, 11975–11986. https://proceedings.mlr.press/v139/yehudai21a.html.

(21) Mao, Z.; Li, W.; Tan, J. Dielectric Tensor Prediction for Inorganic Materials Using Latent Information from Preferred Potential. *npj Comput. Mater.* **2024**, *10*, 265. https://doi.org/10.1038/s41524-024-01450-z.

(22) Uchiyama, R.; Nakajima, Y.; Tanaka, Y.; Seino, J. Impact of Local Descriptors Derived from Machine Learning Potentials in Graph Neural Networks for Molecular Property Prediction. arXiv **2026**, arXiv:2602.03046. https://doi.org/10.48550/arXiv.2602.03046.

(23) Takamoto, S.; Shinagawa, C.; Motoki, D.; Nakago, K.; Li, W.; Kurata, I.; Watanabe, T.; Yayama, Y.; Iriguchi, H.; Asano, Y.; Onodera, T.; Ishii, T.; Kudo, T.; Ono, H.; Sawada, R.; Ishitani, R.; Ong, M.; Yamaguchi, T.; Kataoka, T.; Hayashi, A.; Charoenphakdee, N.; Ibuka, T. Towards Universal Neural Network Potential for Material Discovery Applicable to Arbitrary Combination of 45 Elements. *Nat. Commun.* **2022**, *13*, 2991. https://doi.org/10.1038/s41467-022-30687-9.

(24) Satorras, V. G.; Hoogeboom, E.; Welling, M. E(n) Equivariant Graph Neural Networks. *Proc. Mach. Learn. Res.* **2021**, *139*, 9323–9332. https://proceedings.mlr.press/v139/satorras21a.html.

(25) Ivković, Ž.; Jover, J.; Harvey, J. Transfer Learning Based on Atomic Feature Extraction for the Prediction of Experimental $^{13}C$ Chemical Shifts. *Digital Discovery* **2024**, *3*, 2242–2251. https://doi.org/10.1039/D4DD00168K.

(26) Bojan, M.; Vedula, S.; Maddipatla, S. A.; Sellam, N.; Rzayev, A.; Napoli, F.; Schanda, P.; Bronstein, A. Representing Local Protein Environments with Machine Learning Force Fields. In *Proceedings of the 14th International Conference on Learning Representations (ICLR 2026)*; **2026**, pp 100760–100799. https://proceedings.iclr.cc/paper_files/paper/2026/hash/a42c8dec2b59aa9be9d60095877b384a-Abstract-Conference.html.

(27) Levine, D. S.; Shuaibi, M.; Spotte-Smith, E. W. C.; Taylor, M. G.; Hasyim, M. R.; Michel, K.; Batatia, I.; Csányi, G.; Dzamba, M.; Eastman, P.; Frey, N. C.; Fu, X.; Gharakhanyan, V.; Krishnapriyan, A. S.; Rackers, J. A.; Raja, S.; Rizvi, A.; Rosen, A. S.; Ulissi, Z.; Vargas, S.; Zitnick, C. L.; Blau, S. M.; Wood, B. M. The Open Molecules 2025 (OMol25) Dataset, Evaluations, and Models. arXiv **2026**, arXiv:2505.08762v2. https://doi.org/10.48550/arXiv.2505.08762.

(28) Fu, X.; Wood, B. M.; Barroso-Luque, L.; Levine, D. S.; Gao, M.; Dzamba, M.; Zitnick, C. L. Learning Smooth and Expressive Interatomic Potentials for Physical Property Prediction. *Proc. Mach. Learn. Res.* **2025**, *267*, 17875–17893. https://proceedings.mlr.press/v267/fu25h.html.

(29) Wood, B. M.; Dzamba, M.; Fu, X.; Gao, M.; Shuaibi, M.; Barroso-Luque, L.; Abdelmaqsoud, K.; Gharakhanyan, V.; Kitchin, J. R.; Levine, D. S.; Michel, K.; Sriram, A.; Cohen, T.; Das, A.; Rizvi, A.; Sahoo, S. J.; Ulissi, Z. W.; Zitnick, C. L. UMA: A Family of Universal Models for Atoms. *Advances in Neural Information Processing Systems* **2025**, *38*, 143528–143564. https://doi.org/10.52202/085713-4310.

(30) Kovács, D. P.; Moore, J. H.; Browning, N. J.; Batatia, I.; Horton, J. T.; Pu, Y.; Kapil, V.; Witt, W. C.; Magdău, I.-B.; Cole, D. J.; Csányi, G. MACE-OFF: Short-Range Transferable Machine Learning Force Fields for Organic Molecules. *J. Am. Chem. Soc.* **2025**, *147*, 17598–17611. https://doi.org/10.1021/jacs.4c07099.

(31) Bartók, A. P.; Kondor, R.; Csányi, G. On Representing Chemical Environments. *Phys. Rev. B* **2013**, *87*, 184115. https://doi.org/10.1103/PhysRevB.87.184115.

(32) Behler, J. Atom-Centered Symmetry Functions for Constructing High-Dimensional Neural Network Potentials. *J. Chem. Phys.* **2011**, *134*, 074106. https://doi.org/10.1063/1.3553717.

(33) Shintani, D.; Iwase, S.; Oshiki, J.; Shinohara, K.; Charoenphakdee, N.; Hiramatsu, M.; Tsuboi, Y.; Asano, Y.; Akita, H.; Zhuang, Y.-B.; Takamoto, S.; Shinagawa, C. Technical Note on Matlantis PFP v9: Extending the Element and Domain Coverage of the $r^2$SCAN Training Data. *arXiv* **2026**, arXiv:2611.23873. https://arxiv.org/abs/2611.23873.

(34) Himanen, L.; Jäger, M. O. J.; Morooka, E. V.; Federici Canova, F.; Ranawat, Y. S.; Gao, D. Z.; Rinke, P.; Foster, A. S. DScribe: Library of Descriptors for Machine Learning in Materials Science. *Comput. Phys. Commun.* **2020**, *247*, 106949. https://doi.org/10.1016/j.cpc.2019.106949.

(35) Laakso, J.; Himanen, L.; Homm, H.; Morooka, E. V.; Jäger, M. O. J.; Todorović, M.; Rinke, P. Updates to the DScribe Library: New Descriptors and Derivatives. *J. Chem. Phys.* **2023**, *158*, 234802. https://doi.org/10.1063/5.0151031.

(36) Zhou, G.; Gao, Z.; Ding, Q.; Zheng, H.; Xu, H.; Wei, Z.; Zhang, L.; Ke, G. Uni-Mol: A Universal 3D Molecular Representation Learning Framework. In *The Eleventh International Conference on Learning Representations*; **2023**. https://openreview.net/forum?id=6K2RM6wVqKu.

(37) Frisch, M. J.; Trucks, G. W.; Schlegel, H. B.; Scuseria, G. E.; Robb, M. A.; Cheeseman, J. R.; Scalmani, G.; Barone, V.; Petersson, G. A.; Nakatsuji, H.; Li, X.; Caricato, M.; Marenich, A. V.; Bloino, J.; Janesko, B. G.; Gomperts, R.; Mennucci, B.; Hratchian, H. P.; Ortiz, J. V.; Izmaylov, A. F.; Sonnenberg, J. L.; Williams-Young, D.; Ding, F.; Lipparini, F.; Egidi, F.; Goings, J.; Peng, B.; Petrone, A.; Henderson, T.; Ranasinghe, D.; Zakrzewski, V. G.; Gao, J.; Rega, N.; Zheng, G.; Liang, W.; Hada, M.; Ehara, M.; Toyota, K.; Fukuda, R.; Hasegawa, J.; Ishida, M.; Nakajima, T.; Honda, Y.; Kitao, O.; Nakai, H.; Vreven, T.; Throssell, K.; Montgomery, J. A., Jr.; Peralta, J. E.; Ogliaro, F.; Bearpark, M. J.; Heyd, J. J.; Brothers, E. N.; Kudin, K. N.; Staroverov, V. N.; Keith, T. A.; Kobayashi, R.; Normand, J.; Raghavachari, K.; Rendell, A. P.; Burant, J. C.; Iyengar, S. S.; Tomasi, J.; Cossi, M.; Millam, J. M.; Klene, M.; Adamo, C.; Cammi, R.; Ochterski, J. W.; Martin, R. L.; Morokuma, K.; Farkas, O.; Foresman, J. B.; Fox, D. J. Gaussian 16, Revision A.03; Gaussian, Inc.: Wallingford, CT, **2016**. https://gaussian.com/citation_a03/.

(38) Grimme, S.; Ehrlich, S.; Goerigk, L. Effect of the Damping Function in Dispersion Corrected Density Functional Theory. *J. Comput. Chem.* **2011**, *32*, 1456–1465. https://doi.org/10.1002/jcc.21759.

(39) Ramakrishnan, R.; Dral, P. O.; Rupp, M.; von Lilienfeld, O. A. Quantum Chemistry Structures and Properties of 134 Kilo Molecules. *Sci. Data* **2014**, *1*, 140022. https://doi.org/10.1038/sdata.2014.22.

**Supporting Information**

# Pretrained Machine Learning Potential Descriptors Improve NMR Shielding Predictions for Large Molecules

Ryoichi Uchiyama[a], Yuya Nakajima[b,c], Yuta Tanaka[c], Junji Seino[a,b,*]

[a] Department of Chemistry and Biochemistry, Graduate School of Advanced Science and Engineering, Waseda University, Tokyo, 169-8555, Japan

[b] Waseda Research Institute for Science and Engineering, Waseda University, Tokyo, 169-8555, Japan

[c] AI Innovation Department, ENEOS Holdings, Inc., 8, Chidoricho, Nakaku, Yokohama, Kanagawa, 231-0815, Japan

E-mail: j-seino@aoni.waseda.jp

# Contents

# S1 Supporting Figures

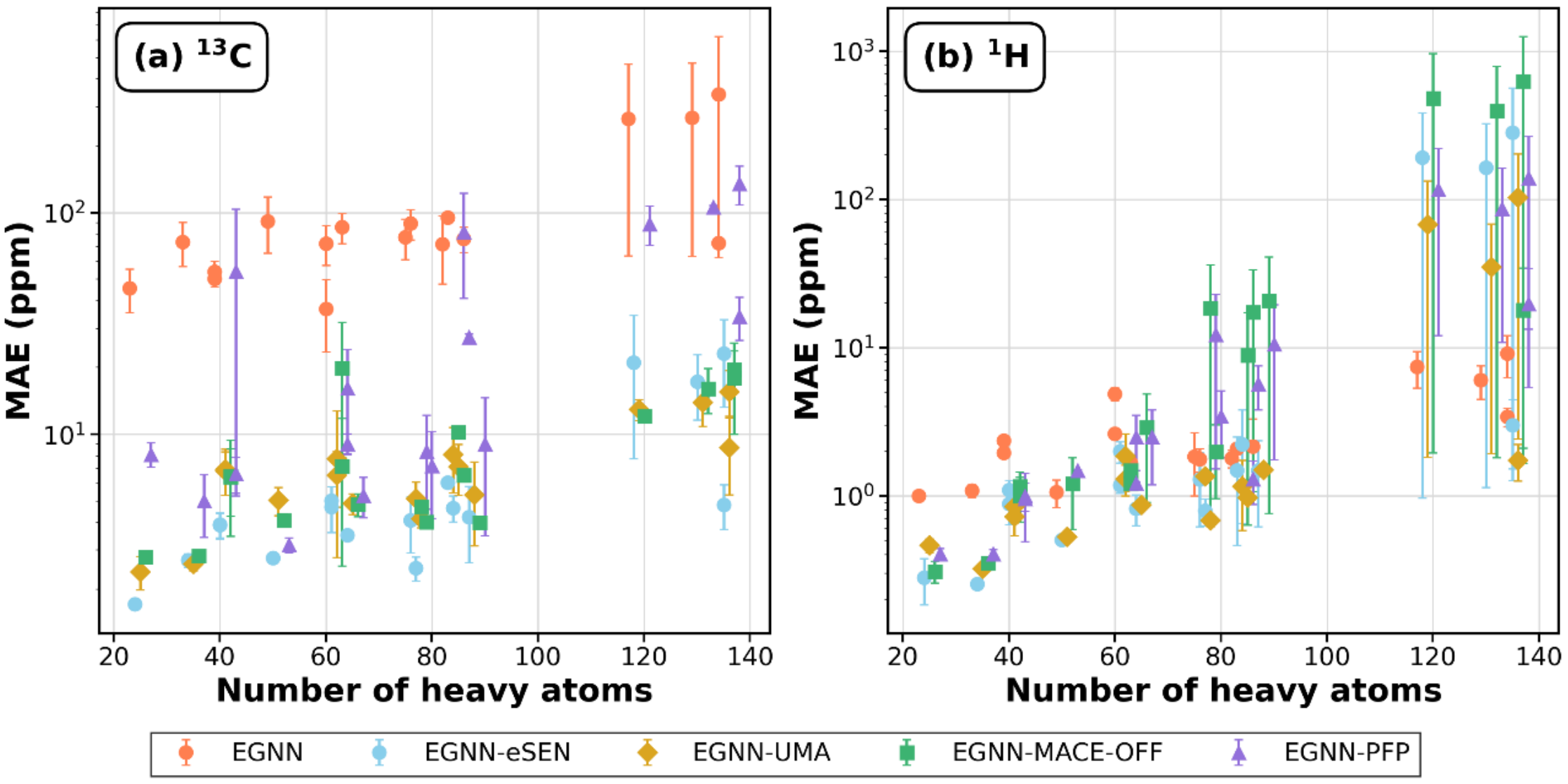

**Figure S1.** Per-molecule mean absolute error (MAE) for (a) $^{13}C$ and (b) $^{1}H$ shielding in the 17 large molecules with fully connected graphs. The horizontal axis shows the number of heavy atoms, and the vertical axis shows MAE on a logarithmic scale. Each point is the mean for training seeds 42 and 43. The ends of each error bar mark the individual values. Points for the same molecule are offset horizontally for clarity.

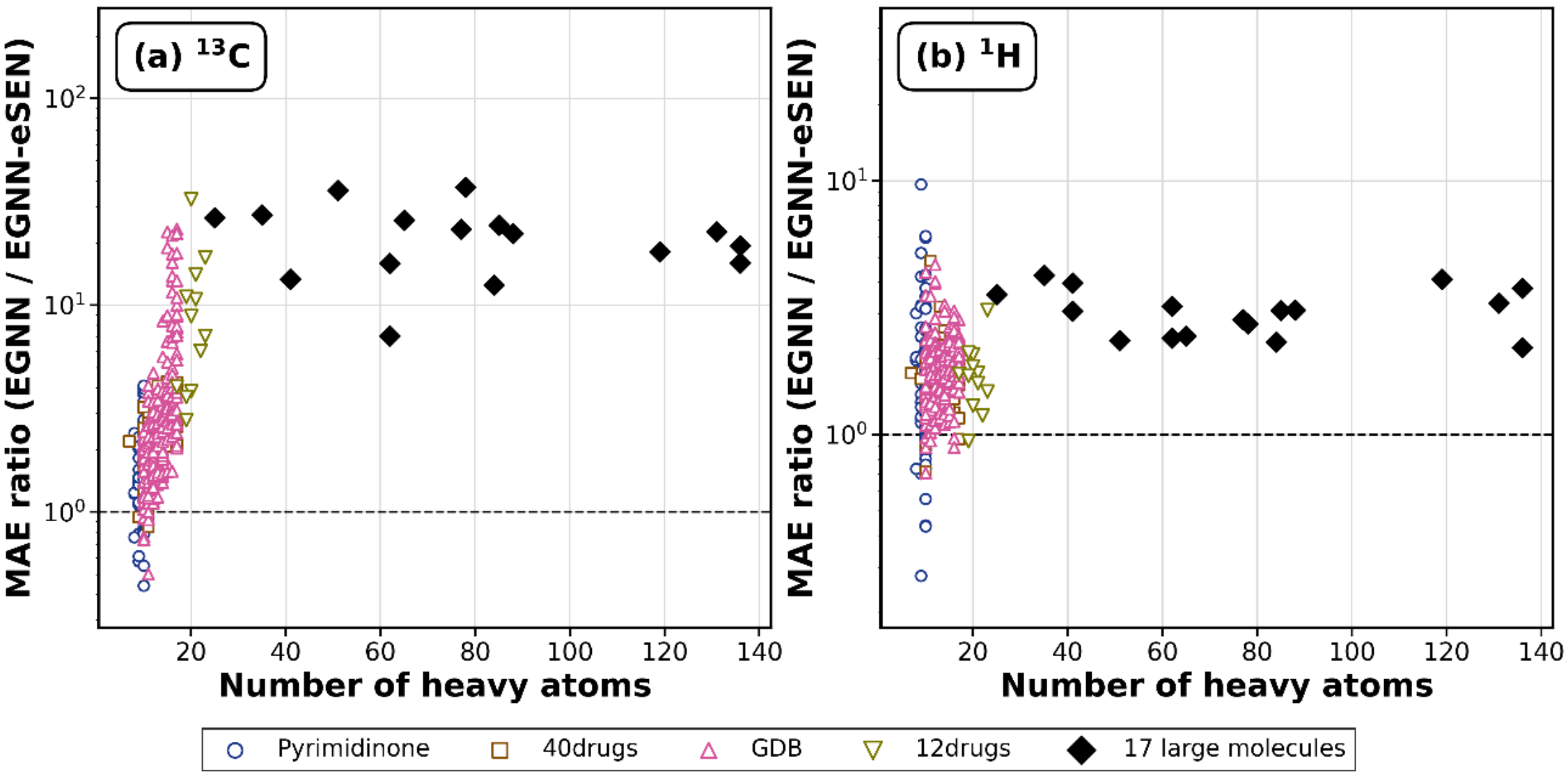

**Figure S2.** Ratio of the per-molecule MAEs of EGNN and EGNN-eSEN as a function of the number of heavy atoms for (a) $^{13}C$ and (b) $^{1}H$. Each point represents one molecule from the four external data sets or the set of 17 large molecules. For each model, the MAE was first averaged over the two training seeds. The ratio is the EGNN mean divided by the EGNN-eSEN mean. Values above the dashed line at 1 indicate a lower MAE for EGNN-eSEN.

# S2 Supporting Tables

**Table S1.** Maximum interatomic distance in each data set and the number of molecules containing at least one atom pair separated by more than $r_{max}$.

| Data set | Molecules | Maximum distance (Å) | Beyond $r_{max}$ ($^{13}C$) | Beyond $r_{max}$ ($^{1}H$) |
| --- | --- | --- | --- | --- |
| QM9NMR $^{13}C$, training | 78,479 | 11.86 | 0 | — |
| QM9NMR $^{13}C$, validation | 26,158 | 11.72 | 0 | — |
| QM9NMR $^{13}C$, test | 26,156 | 12.04 | 1 | — |
| QM9NMR $^{1}H$, training | 78,474 | 12.04 | — | 0 |
| QM9NMR $^{1}H$, validation | 26,158 | 11.59 | — | 0 |
| QM9NMR $^{1}H$, test | 26,157 | 11.74 | — | 0 |
| Pyrimidinone | 113 | 6.88 | 0 | 0 |
| 40drugs | 38 | 13.27 | 1 | 1 |
| GDB | 200 | 13.10 | 6 | 4 |
| 12drugs | 12 | 15.25 | 3 | 3 |
| 17 large molecules | 17 | 31.73 | 16 | 16 |

The cutoff for each nucleus was the maximum interatomic distance in its QM9NMR training set (11.86 Å for $^{13}C$ and 12.04 Å for $^{1}H$). A dash indicates a split defined for the other nucleus.

**Table S2.** Per-molecule MAE (ppm) for $^{13}C$ shielding in the 17 large molecules. The two values in each cell are the means over the two training seeds for the fully connected graph and the graph with distance cutoff $r_{max}$, respectively.

| Molecule (heavy atoms) | EGNN | eSEN | UMA | MACE-OFF | PFP | SOAP | ACSF |
|---|---|---|---|---|---|---|---|
| Strychnine (25) | 45.5 / 45.5 | 1.72 / 1.72 | 2.40 / 2.40 | 2.80 / 2.80 | 8.13 / 8.13 | 8.03 / 8.03 | 51.6 / 51.6 |
| Nirmatrelvir (35) | 73.8 / 74.0 | 2.70 / 2.70 | 2.60 / 2.60 | 2.84 / 2.84 | 5.01 / 5.00 | 7.98 / 7.98 | 42.6 / 42.6 |
| Sotorasib (41) | 54.0 / 50.7 | 3.91 / 3.79 | 6.82 / 6.69 | 6.46 / 5.76 | 6.65 / 6.83 | 11.8 / 10.7 | 37.6 / 37.8 |
| Atorvastatin (41) | 50.5 / 47.5 | 3.89 / 3.56 | 6.94 / 6.56 | 6.44 / 5.86 | 54.5 / 54.5 | 9.41 / 8.50 | 34.4 / 34.4 |
| Erythromycin (51) | 91.6 / 93.9 | 2.77 / 2.61 | 5.04 / 4.94 | 4.09 / 4.05 | 3.17 / 3.06 | 8.21 / 7.43 | 55.8 / 55.4 |
| Paclitaxel (62) | 72.7 / 72.9 | 4.70 / 4.57 | 6.53 / 6.44 | 7.17 / 6.98 | 16.2 / 14.2 | 12.3 / 11.8 | 97.5 / 98.3 |
| 4CzIPN (62) | 36.7 / 34.5 | 5.03 / 4.86 | 7.77 / 7.40 | 20.0 / 19.3 | 9.08 / 9.28 | 20.1 / 20.0 | 112 / 115 |
| Rapamycin (65) | 85.8 / 88.5 | 3.51 / 3.43 | 4.88 / 4.86 | 4.82 / 4.71 | 5.31 / 4.83 | 16.8 / 16.5 | 66.4 / 61.2 |
| β-Cyclodextrin (77) | 77.4 / 83.0 | 4.09 / 3.56 | 5.14 / 5.14 | 4.73 / 4.68 | 8.40 / 5.51 | 16.7 / 11.9 | 96.6 / 95.8 |
| Cucurbit[7]uril (84) | 72.0 / 74.0 | 6.07 / 5.93 | 8.10 / 8.14 | 10.2 / 10.1 | 81.7 / 60.4 | 6.24 / 6.72 | 398 / 390 |
| γ-Cyclodextrin (88) | 76.0 / 80.6 | 4.24 / 3.62 | 5.33 / 5.60 | 4.01 / 3.96 | 9.06 / 6.30 | 18.7 / 12.7 | 107 / 108 |
| Valinomycin (78) | 89.2 / 92.8 | 2.49 / 2.50 | 4.16 / 4.04 | 4.03 / 3.93 | 7.21 / 6.82 | 8.04 / 8.60 | 70.8 / 67.7 |
| Cyclosporin A (85) | 95.1 / 107 | 4.65 / 4.40 | 7.15 / 6.48 | 6.56 / 6.25 | 27.4 / 19.4 | 11.3 / 10.4 | 108 / 111 |
| Gramicidin A (136) | 72.7 / 85.2 | 4.82 / 4.40 | 8.71 / 8.86 | 17.9 / 14.6 | 34.1 / 18.3 | 13.8 / 11.5 | 159 / 190 |
| Zervamicin IIB (131) | 269 / 281 | 17.2 / 12.4 | 13.9 / 13.6 | 16.1 / 15.6 | 106 / 17.2 | 22.7 / 11.5 | 174 / 219 |
| Trichotoxin A50E (119) | 265 / 306 | 21.1 / 16.9 | 12.9 / 12.6 | 12.1 / 12.6 | 89.0 / 13.5 | 24.4 / 13.4 | 160 / 199 |
| Chrysospermin C (136) | 342 / 327 | 23.1 / 20.4 | 15.6 / 15.2 | 19.6 / 19.1 | 135 / 15.9 | 27.6 / 12.5 | 168 / 226 |

Numbers in parentheses are heavy-atom counts. EGNN denotes the baseline without an added descriptor. The other column headings identify the descriptor added to EGNN. For trichotoxin A50E, the MAEs with the distance cutoff were 12.597 ppm for MACE-OFF and 12.629 ppm for UMA.

**Table S3.** Per-molecule MAE (ppm) for $^1H$ shielding in the 17 large molecules. The two values in each cell are the means over the two training seeds for the fully connected graph and the graph with distance cutoff $r_{max}$, respectively.

| Molecule (heavy atoms) | EGNN | eSEN | UMA | MACE-OFF | PFP | SOAP | ACSF |
| --- | --- | --- | --- | --- | --- | --- | --- |
| Strychnine (25) | 1.00 / 1.00 | 0.281 / 0.281 | 0.462 / 0.462 | 0.310 / 0.310 | 0.405 / 0.405 | 0.325 / 0.325 | 698 / 698 |
| Nirmatrelvir (35) | 1.08 / 1.08 | 0.254 / 0.254 | 0.323 / 0.323 | 0.352 / 0.352 | 0.407 / 0.407 | 0.411 / 0.411 | 146 / 146 |
| Sotorasib (41) | 1.95 / 1.84 | 0.881 / 0.464 | 0.725 / 0.605 | 1.00 / 0.582 | 0.958 / 0.430 | 2.78 / 2.79 | 140 / 130 |
| Atorvastatin (41) | 2.35 / 2.32 | 1.09 / 0.755 | 0.850 / 0.777 | 1.16 / 0.809 | 1.00 / 0.735 | 0.865 / 0.880 | 209 / 220 |
| Erythromycin (51) | 1.06 / 1.05 | 0.505 / 0.449 | 0.528 / 0.522 | 1.20 / 0.497 | 1.48 / 1.46 | 0.667 / 0.643 | 389 / 375 |
| Paclitaxel (62) | 2.63 / 2.62 | 1.18 / 1.09 | 1.30 / 1.28 | 1.21 / 1.13 | 2.50 / 2.48 | 0.951 / 0.940 | 872 / 867 |
| 4CzIPN (62) | 4.89 / 4.77 | 1.99 / 1.48 | 1.85 / 1.70 | 1.49 / 1.26 | 1.22 / 1.19 | 1.04 / 1.07 | 5167 / 5422 |
| Rapamycin (65) | 1.67 / 1.55 | 0.820 / 0.631 | 0.870 / 0.844 | 2.89 / 0.780 | 2.50 / 1.63 | 0.896 / 0.754 | 1061 / 874 |
| β-Cyclodextrin (77) | 1.84 / 1.56 | 1.29 / 0.550 | 1.35 / 1.27 | 18.5 / 0.586 | 12.2 / 7.97 | 0.975 / 0.839 | 692 / 436 |
| Cucurbit[7]uril (84) | 1.79 / 1.64 | 1.48 / 0.708 | 1.16 / 1.12 | 8.92 / 1.84 | 1.30 / 1.10 | 1.02 / 0.935 | 1875 / 1155 |
| γ-Cyclodextrin (88) | 2.14 / 1.70 | 1.49 / 0.548 | 1.49 / 1.39 | 20.8 / 0.591 | 10.6 / 6.88 | 1.01 / 0.862 | 719 / 471 |
| Valinomycin (78) | 1.76 / 1.63 | 0.792 / 0.596 | 0.685 / 0.684 | 1.98 / 0.713 | 3.45 / 3.23 | 0.875 / 0.821 | 1077 / 1143 |
| Cyclosporin A (85) | 2.09 / 1.76 | 2.23 / 0.572 | 0.973 / 0.872 | 17.3 / 0.813 | 5.69 / 2.13 | 1.52 / 1.11 | 1277 / 1489 |
| Gramicidin A (136) | 3.41 / 3.12 | 2.99 / 1.42 | 1.74 / 1.69 | 18.0 / 1.43 | 19.8 / 13.6 | 4.28 / 1.88 | 2639 / 2337 |
| Zervamicin IIB (131) | 6.01 / 2.87 | 163 / 0.869 | 35.0 / 1.87 | 397 / 1.39 | 86.6 / 21.0 | 425 / 1.08 | 2842 / 2740 |
| Trichotoxin A50E (119) | 7.41 / 3.16 | 192 / 0.770 | 67.8 / 1.81 | 482 / 1.35 | 117 / 31.0 | 361 / 1.07 | 3177 / 3169 |
| Chrysospermin C (136) | 9.15 / 3.71 | 282 / 0.982 | 103 / 2.12 | 627 / 1.56 | 139 / 34.1 | 1016 / 1.21 | 3269 / 3164 |

Numbers in parentheses are heavy-atom counts. EGNN denotes the baseline without an added descriptor. The other column headings identify the descriptor added to EGNN.

**Table S4.** Parameters and preprocessing for the SOAP and ACSF descriptors.

| Descriptor | Parameter | Setting |
| --- | --- | --- |
| SOAP | Cutoff radius | 5.0 Å |
| | $n_{\text{max}}$, $l_{\text{max}}$ | 4, 3 |
| | Gaussian width | 0.5 Å |
| | Standardization | All atoms in molecules common to the $^{13}C$ and $^{1}H$ training sets |
| | Principal component analysis | 256 components fitted to 400,000 atoms sampled at random from these training atoms (97.6% cumulative explained variance) |
| ACSF | Cutoff radius | 6.0 Å |
| | $G^2$ ($\eta$, $R_s$) | At $R_s = 0$ Å, $\eta$ = 0.05, 0.5, and 2 Å$^{-2}$. At $\eta = 0.5$ Å$^{-2}$, $R_s$ = 1.5, 2.5, 3.5, 4.5, and 5.5 Å. |
| | $G^4$ ($\eta$, $\zeta$, $\lambda$) | All combinations of $\eta$ = 0.005 and 0.05 Å$^{-2}$, $\zeta$ = 1 and 4, and $\lambda = \pm 1$ |
| | Dimension | 165 (5 elements × [1 $G^1$ + 8 $G^2$] + 15 element pairs × 8 $G^4$) |
| | Standardization | Same training atoms as for SOAP |
| Both | Elements | H, C, N, O, F |
| | Software | DScribe v2.1.2 |
| | Preprocessing | The transformations fitted to the training atoms were shared by the $^{13}C$ and $^{1}H$ models and applied to the validation, test, and extrapolation sets. |

**Table S5.** MAE (ppm) for EGNN baselines retrained with edges between atom pairs within 5 Å. The cut5 model uses all four geometric features. The local baseline (local5) uses only the distance to the nearest atom and the number of neighbors within 3 Å. Values are means ± sample standard deviations over the two training seeds.

| Set or molecule (heavy atoms) | cut5, $^{13}C$ | local5, $^{13}C$ | cut5, $^{1}H$ | local5, $^{1}H$ |
| --- | --- | --- | --- | --- |
| QM9NMR test set | 0.557 ± 0.001 | 0.598 ± 0.009 | 0.0484 ± 0.0022 | 0.0488 ± 0.0032 |
| Strychnine (25) | 17.5 ± 10.7 | 26.7 ± 19.2 | 0.629 ± 0.140 | 0.761 ± 0.035 |
| Nirmatrelvir (35) | 32.2 ± 2.9 | 15.0 ± 14.4 | 0.425 ± 0.144 | 0.576 ± 0.244 |
| Sotorasib (41) | 28.9 ± 6.7 | 10.1 ± 2.1 | 0.973 ± 0.116 | 0.792 ± 0.022 |
| Atorvastatin (41) | 40.6 ± 4.6 | 10.7 ± 8.9 | 1.35 ± 0.29 | 0.611 ± 0.049 |
| Erythromycin (51) | 245 ± 250 | 24.6 ± 21.3 | 0.852 ± 0.060 | 0.405 ± 0.108 |
| Paclitaxel (62) | 68.5 ± 24.6 | 24.5 ± 15.9 | 1.57 ± 0.09 | 0.847 ± 0.162 |
| 4CzIPN (62) | 49.4 ± 18.4 | 11.4 ± 9.5 | 2.06 ± 0.24 | 1.14 ± 0.29 |
| Rapamycin (65) | 1362 ± 1803 | 17.7 ± 14.0 | 1.15 ± 0.12 | 0.409 ± 0.050 |
| β-Cyclodextrin (77) | 1846 ± 2496 | 28.3 ± 22.8 | 1.50 ± 0.28 | 0.947 ± 0.074 |
| Cucurbit[7]uril (84) | 927 ± 1207 | 40.0 ± 27.4 | 0.862 ± 0.530 | 1.46 ± 0.13 |
| γ-Cyclodextrin (88) | 2026 ± 2756 | 30.9 ± 28.0 | 1.34 ± 0.13 | 0.809 ± 0.012 |
| Valinomycin (78) | 1421 ± 1879 | 23.6 ± 19.2 | 1.25 ± 0.10 | 0.572 ± 0.192 |
| Cyclosporin A (85) | 1294 ± 1698 | 28.8 ± 16.8 | 1.15 ± 0.01 | 0.548 ± 0.161 |
| Gramicidin A (136) | 2474 ± 3377 | 26.1 ± 16.2 | 2.25 ± 0.15 | 1.11 ± 0.28 |
| Zervamicin IIB (131) | 1836 ± 2475 | 26.5 ± 18.1 | 8.41 ± 8.99 | 0.847 ± 0.198 |
| Trichotoxin A50E (119) | 1714 ± 2292 | 25.1 ± 17.9 | 6.75 ± 5.59 | 0.739 ± 0.304 |
| Chrysospermin C (136) | 1354 ± 1789 | 26.7 ± 18.3 | 9.06 ± 8.57 | 0.891 ± 0.318 |

**Table S6.** Training settings for NMRNet. The initial weights were taken from Uni-Mol pretrained on molecular structures alone. The learning rate, batch size, warmup, number of epochs, and loss function were those used for liquid-state NMR predictions with NMRNet. NMRNet and Uni-Mol are described in refs 18 and 36 of the main text, respectively.

| Parameter | Setting |
| --- | --- |
| Initial weights | mol_pre_all_h_220816.pt (Uni-Mol pretrained on molecular structures alone, without an NMR output layer) |
| Architecture | unimol_large (15 layers, embedding dimension 512, feed-forward hidden dimension 2,048, 64 attention heads) |
| Layers updated | All layers |
| Input | All atoms, including hydrogen. Distances between all pairs of atoms were expanded in Gaussian functions without a distance cutoff. |
| Loss | MAE over atoms of the target nucleus |
| Target scaling | Standardization using atoms of the target nucleus in the training set |
| Optimizer | Adam ($\beta = (0.9, 0.99)$, $\varepsilon = 10^{-6}$) |
| Peak learning rate | $1 \times 10^{-3}$ ($^{13}C$), $5 \times 10^{-3}$ ($^{1}H$) |
| Learning rate schedule | Linear warmup over the first 6% of training steps, followed by linear decay to zero |
| Weight decay | 0 |
| Gradient clipping | Maximum gradient norm of 1.0 |
| Dropout rate | 0.1 |
| Batch size | 16 |
| Epochs | 200 ($^{13}C$), 400 ($^{1}H$) |
| Model selection | After training was complete, the weights from the epoch with the lowest validation MAE were selected. |
| Precision | fp16 |
| Data split | Same folds and exclusions as for EGNN. Folds 0–2 were used for training, fold 3 for validation, and fold 4 for testing. |

**Table S7.** Performance of EGNN-ACSF, EGNN-UMA, EGNN-MACE-OFF, and EGNN-PFP on the four external data sets. The MAE (ppm) is given as the mean ± sample standard deviation over the two training seeds. The coefficient of determination ($R^2$) is the mean over the same two seeds.

| Test set | Model | $^{13}C$ MAE | $^{13}C$ $R^2$ | $^{1}H$ MAE | $^{1}H$ $R^2$ |
| --- | --- | --- | --- | --- | --- |
| Pyrimidinone | EGNN-ACSF | 2.06 ± 0.05 | 0.9970 | 0.173 ± 0.019 | 0.9836 |
| | EGNN-UMA | 0.80 ± 0.03 | 0.9996 | 0.052 ± 0.001 | 0.9988 |
| | EGNN-MACE-OFF | 0.89 ± 0.01 | 0.9995 | 0.083 ± 0.007 | 0.9963 |
| | EGNN-PFP | 1.04 ± 0.06 | 0.9993 | 0.097 ± 0.003 | 0.9950 |
| 40drugs | EGNN-ACSF | 5.85 ± 0.89 | 0.9362 | 8.403 ± 4.749 | −676.55 |
| | EGNN-UMA | 1.32 ± 0.07 | 0.9989 | 0.141 ± 0.003 | 0.9913 |
| | EGNN-MACE-OFF | 1.71 ± 0.09 | 0.9981 | 0.168 ± 0.001 | 0.9830 |
| | EGNN-PFP | 1.63 ± 0.03 | 0.9982 | 0.152 ± 0.007 | 0.9890 |
| GDB | EGNN-ACSF | 12.2 ± 6.0 | 0.7301 | 54.4 ± 40.7 | −56788.61 |
| | EGNN-UMA | 1.40 ± 0.02 | 0.9985 | 0.130 ± 0.004 | 0.9918 |
| | EGNN-MACE-OFF | 1.65 ± 0.00 | 0.9979 | 0.139 ± 0.004 | 0.9905 |
| | EGNN-PFP | 1.77 ± 0.02 | 0.9976 | 0.140 ± 0.005 | 0.9886 |
| 12drugs | EGNN-ACSF | 18.8 ± 3.7 | 0.5995 | 85.0 ± 25.9 | −11885.97 |
| | EGNN-UMA | 2.06 ± 0.03 | 0.9970 | 0.264 ± 0.021 | 0.9822 |
| | EGNN-MACE-OFF | 2.62 ± 0.21 | 0.9955 | 0.258 ± 0.016 | 0.9830 |
| | EGNN-PFP | 3.25 ± 1.31 | 0.9419 | 0.259 ± 0.014 | 0.9794 |

**Table S8.** Per-molecule MAE (ppm) for NMRNet on the 17 large molecules. Values are means ± sample standard deviations over the two training seeds.

| Molecule (heavy atoms) | $^{13}C$ | $^{1}H$ |
| --- | --- | --- |
| Strychnine (25) | 6.56 ± 0.17 | 0.299 ± 0.001 |
| Nirmatrelvir (35) | 2.77 ± 0.38 | 0.179 ± 0.002 |
| Sotorasib (41) | 5.77 ± 0.25 | 0.798 ± 0.040 |
| Atorvastatin (41) | 3.62 ± 0.06 | 0.446 ± 0.006 |
| Erythromycin (51) | 2.73 ± 0.21 | 0.257 ± 0.000 |
| Paclitaxel (62) | 3.53 ± 1.35 | 0.548 ± 0.000 |
| 4CzIPN (62) | 5.42 ± 0.71 | 0.519 ± 0.018 |
| Rapamycin (65) | 2.58 ± 0.05 | 0.258 ± 0.019 |
| β-Cyclodextrin (77) | 3.69 ± 0.15 | 0.601 ± 0.003 |
| Cucurbit[7]uril (84) | 16.3 ± 0.4 | 1.41 ± 0.02 |
| γ-Cyclodextrin (88) | 3.01 ± 0.63 | 0.474 ± 0.005 |
| Valinomycin (78) | 6.62 ± 0.51 | 0.301 ± 0.015 |
| Cyclosporin A (85) | 10.4 ± 1.6 | 0.396 ± 0.014 |
| Gramicidin A (136) | 14.6 ± 2.8 | 0.986 ± 0.109 |
| Zervamicin IIB (131) | 11.6 ± 0.3 | 0.539 ± 0.010 |
| Trichotoxin A50E (119) | 10.0 ± 0.5 | 0.439 ± 0.062 |
| Chrysospermin C (136) | 11.0 ± 0.4 | 0.488 ± 0.017 |

**Table S9.** Per-molecule $R^2$ for $^{13}C$ shielding in the 17 large molecules using the graph with distance cutoff $r_{max}$. Values are means over the two training seeds.

| Molecule (heavy atoms) | EGNN | eSEN | UMA | MACE-OFF | PFP | SOAP | ACSF |
| --- | --- | --- | --- | --- | --- | --- | --- |
| Strychnine (25) | −0.5329 | **0.9979** | 0.9940 | 0.9941 | 0.8669 | 0.8356 | −1.1451 |
| Nirmatrelvir (35) | −1.3803 | 0.9958 | **0.9963** | 0.9948 | 0.9673 | 0.9472 | −0.1071 |
| Sotorasib (41) | −0.3151 | **0.9913** | 0.9702 | 0.9748 | 0.9381 | 0.9117 | 0.0561 |
| Atorvastatin (41) | −0.4446 | **0.9905** | 0.9652 | 0.9483 | −45.68 | 0.9294 | 0.0168 |
| Erythromycin (51) | −4.5442 | **0.9949** | 0.9714 | 0.9869 | 0.9923 | 0.9522 | −1.2003 |
| Paclitaxel (62) | −2.0038 | **0.9856** | 0.9711 | 0.9439 | 0.6701 | 0.8898 | −5.6362 |
| 4CzIPN (62) | −15.33 | **0.6490** | 0.0086 | −5.4609 | −1.3213 | −5.5641 | −265.12 |
| Rapamycin (65) | −2.0427 | **0.9934** | 0.9863 | 0.9865 | 0.9872 | 0.7397 | −0.7102 |
| β-Cyclodextrin (77) | −67.01 | **0.8375** | 0.6837 | 0.7070 | 0.6119 | −1.0406 | −93.42 |
| Cucurbit[7]uril (84) | −2.6130 | **0.9779** | 0.9494 | 0.9414 | −3.4898 | 0.9561 | −130.06 |
| γ-Cyclodextrin (88) | −66.86 | **0.8101** | 0.5568 | 0.7551 | 0.2685 | −2.2836 | −128.62 |
| Valinomycin (78) | −1.9326 | **0.9971** | 0.9938 | 0.9928 | 0.9702 | 0.9651 | −0.9240 |
| Cyclosporin A (85) | −3.3512 | **0.9894** | 0.9803 | 0.9808 | −0.1610 | 0.9298 | −4.7385 |
| Gramicidin A (136) | −2.1749 | **0.9898** | 0.9591 | 0.8501 | 0.6206 | 0.9399 | −16.24 |
| Zervamicin IIB (131) | −65.06 | 0.7750 | 0.8963 | 0.8427 | 0.6697 | **0.9463** | −21.40 |
| Trichotoxin A50E (119) | −55.13 | 0.6550 | 0.9390 | 0.8772 | 0.8797 | **0.9397** | −14.58 |
| Chrysospermin C (136) | −66.09 | 0.5469 | 0.9133 | 0.7999 | 0.8146 | **0.9401** | −20.31 |

Numbers in parentheses are heavy-atom counts. EGNN denotes the baseline without an added descriptor. The other column headings identify the descriptor added to EGNN. The highest $R^2$ for each molecule is indicated in bold font.

**Table S10.** MAE (ppm) for EGNN-eSEN and EGNN trained without the four geometric node features. Values for the QM9NMR test set and the 17 large molecules are given as means ± sample standard deviations over the two training seeds.

| Set or molecule (heavy atoms) | eSEN, $^{13}C$ | EGNN, $^{13}C$ | eSEN, $^{1}H$ | EGNN, $^{1}H$ |
| --- | --- | --- | --- | --- |
| QM9NMR test set | 0.422 ± 0.004 | 0.583 ± 0.009 | 0.0339 ± 0.0016 | 0.0471 ± 0.0003 |
| Strychnine (25) | 1.69 ± 0.17 | 41.6 ± 0.2 | 0.382 ± 0.029 | 1.16 ± 0.18 |
| Nirmatrelvir (35) | 2.34 ± 0.05 | 82.4 ± 16.2 | 0.347 ± 0.043 | 0.824 ± 0.132 |
| Sotorasib (41) | 3.20 ± 0.12 | 47.3 ± 0.4 | 0.659 ± 0.021 | 1.85 ± 0.49 |
| Atorvastatin (41) | 3.28 ± 0.20 | 40.4 ± 2.8 | 0.987 ± 0.004 | 2.62 ± 0.46 |
| Erythromycin (51) | 4.56 ± 1.33 | 93.0 ± 12.8 | 0.424 ± 0.072 | 0.698 ± 0.213 |
| Paclitaxel (62) | 4.71 ± 0.21 | 50.8 ± 2.9 | 1.52 ± 0.08 | 2.34 ± 0.22 |
| 4CzIPN (62) | 3.77 ± 0.10 | 25.0 ± 9.9 | 2.52 ± 0.07 | 3.99 ± 1.92 |
| Rapamycin (65) | 3.14 ± 0.28 | 80.2 ± 9.9 | 0.668 ± 0.050 | 0.981 ± 0.026 |
| β-Cyclodextrin (77) | 4.32 ± 0.03 | 78.2 ± 8.9 | 0.668 ± 0.291 | 1.67 ± 0.74 |
| Cucurbit[7]uril (84) | 7.82 ± 1.77 | 72.3 ± 18.1 | 0.531 ± 0.098 | 1.27 ± 0.58 |
| γ-Cyclodextrin (88) | 5.27 ± 0.96 | 78.1 ± 11.2 | 0.673 ± 0.337 | 1.78 ± 0.72 |
| Valinomycin (78) | 5.20 ± 1.82 | 87.7 ± 10.3 | 0.725 ± 0.229 | 0.921 ± 0.058 |
| Cyclosporin A (85) | 7.19 ± 0.90 | 89.3 ± 10.5 | 0.750 ± 0.226 | 1.14 ± 0.16 |
| Gramicidin A (136) | 8.47 ± 1.89 | 61.9 ± 3.6 | 1.96 ± 0.07 | 3.15 ± 0.85 |
| Zervamicin IIB (131) | 7.00 ± 1.07 | 71.5 ± 7.9 | 1.22 ± 0.02 | 1.73 ± 0.13 |
| Trichotoxin A50E (119) | 6.75 ± 1.60 | 83.7 ± 9.0 | 0.937 ± 0.050 | 1.16 ± 0.00 |
| Chrysospermin C (136) | 7.20 ± 1.64 | 71.4 ± 6.9 | 1.32 ± 0.03 | 1.60 ± 0.14 |

**Table S11.** Per-molecule $R^2$ for $^1H$ shielding in the 17 large molecules using the graph with distance cutoff $r_{max}$. Values are means over the two training seeds.

| Molecule (heavy atoms) | EGNN | eSEN | UMA | MACE-OFF | PFP | SOAP | ACSF |
| --- | --- | --- | --- | --- | --- | --- | --- |
| Strychnine (25) | 0.6578 | **0.9680** | 0.9334 | 0.9600 | 0.9362 | 0.9428 | $-5.95 \times 10^5$ |
| Nirmatrelvir (35) | 0.3002 | **0.9566** | 0.9308 | 0.9058 | 0.8557 | 0.8758 | $-5.06 \times 10^4$ |
| Sotorasib (41) | 0.0651 | 0.9428 | 0.9106 | 0.9257 | **0.9566** | −38.30 | $-1.34 \times 10^4$ |
| Atorvastatin (41) | −0.0098 | 0.8863 | 0.8765 | **0.8876** | 0.8803 | 0.7075 | $-1.09 \times 10^5$ |
| Erythromycin (51) | −0.0462 | **0.8249** | 0.7119 | 0.7875 | −6.3324 | 0.1751 | $-4.32 \times 10^5$ |
| Paclitaxel (62) | −0.4424 | 0.7478 | 0.6491 | 0.7704 | −14.69 | **0.7760** | $-2.99 \times 10^5$ |
| 4CzIPN (62) | −48.11 | −5.7436 | −6.9983 | **−3.4055** | −3.6448 | −3.4368 | $-1.50 \times 10^8$ |
| Rapamycin (65) | −0.5158 | **0.7451** | 0.5274 | 0.2450 | −13.64 | 0.5024 | $-1.36 \times 10^6$ |
| β-Cyclodextrin (77) | −0.6115 | **0.8096** | 0.1378 | 0.7675 | −304.86 | 0.3786 | $-4.20 \times 10^5$ |
| Cucurbit[7]uril (84) | −2.7396 | **0.0223** | −0.6967 | −26.28 | −6.7060 | −0.8155 | $-2.58 \times 10^6$ |
| γ-Cyclodextrin (88) | −1.3214 | **0.7464** | −0.2511 | 0.6603 | −362.52 | 0.2718 | $-3.71 \times 10^5$ |
| Valinomycin (78) | −0.0972 | **0.8801** | 0.8103 | 0.8267 | −107.88 | 0.5486 | $-5.92 \times 10^5$ |
| Cyclosporin A (85) | −0.5696 | **0.8454** | 0.5886 | 0.6896 | −41.31 | −0.4463 | $-1.57 \times 10^6$ |
| Gramicidin A (136) | −0.4862 | 0.5847 | 0.4653 | **0.6791** | −395.93 | −0.5620 | $-1.01 \times 10^6$ |
| Zervamicin IIB (131) | −1.4698 | **0.7899** | 0.0755 | 0.5094 | $-1.26 \times 10^3$ | 0.5822 | $-2.89 \times 10^6$ |
| Trichotoxin A50E (119) | −3.6666 | **0.8256** | −0.1097 | 0.4664 | $-1.74 \times 10^3$ | 0.5574 | $-6.37 \times 10^6$ |
| Chrysospermin C (136) | −2.9626 | **0.7842** | −0.0263 | 0.5113 | $-1.50 \times 10^3$ | 0.6252 | $-4.07 \times 10^6$ |

Numbers in parentheses are heavy-atom counts. EGNN denotes the baseline without an added descriptor. The other column headings identify the descriptor added to EGNN. The highest $R^2$ for each molecule is indicated in bold font.

**Table S12.** Fractions of carbon and hydrogen atoms in the 17 large molecules with at least one descriptor component outside its training range.

| Descriptor | C atoms | H atoms |
| --- | --- | --- |
| SOAP | 0.0077 | 0.0963 |
| ACSF | 0.8595 | 0.6633 |

The minimum and maximum of each descriptor component were determined separately for each element from all atoms in the $^{13}C$ model’s QM9NMR training set. For each element in the 17 large molecules, the number of atoms with at least one component outside this range was divided by the total number of atoms of that element. The SOAP components were evaluated after principal component analysis and the ACSF components after standardization.